%% file: main.tex
\documentclass[11pt]{article}
\usepackage[margin=.9in]{geometry}
\usepackage{preamble}
\definecolor{localitypurple}{HTML}{7336A3}

\title{The Magic Hierarchy Collapses}
\author{%
    Sabee Grewal\textsuperscript{1,2}\qquad Natalie Parham\textsuperscript{2} \\[.4em]
    \affiliation{\textsuperscript{1}\,IBM Research \qquad \textsuperscript{2}\,Columbia University}
}
\hypersetup{pdfauthor={Sabee Grewal and Natalie Parham}}
\date{}

\begin{document}
 
\maketitle

\begin{abstract}
We show that alternating Clifford computation with shallow quantum circuits eventually stops adding computational power.
The $k$th level of the \emph{magic hierarchy} consists of quantum circuits that alternate at most $k$ times between Clifford circuits and constant-depth quantum circuits. 
We prove that this hierarchy collapses to its fourteenth level, and to its sixth level if we allow exponentially small error.

As a consequence, we show that any constant-depth adaptive quantum circuit with classical feedback in $\TCZ$ can be simulated to exponentially small error using just three rounds of intermediate measurements and only parity feedback.
This implies, for example, that three rounds of measurements suffice to prepare a ground state of the quantum double model of any finite solvable group to exponentially small error.
We also show that the depth hierarchy for $\mathsf{QTC}^0$ collapses.
That is, every circuit family in $\mathsf{QTC}^0$ can be implemented exactly in depth bounded by a universal constant.
\end{abstract}

\vfill
{\small
\noindent
\textbf{A.I.\ disclosure.}
On October 20, 2026, our interactions with ChatGPT Astra~6 led to our first proof that the magic hierarchy collapses.
The original proof gave $\MH = \MH_{16{,}964}$.
We worked through the argument in detail and, with the help of ChatGPT Astra~6, refined the construction and improved the bound to fourteen alternations.
The authors wrote the manuscript with assistance from ChatGPT Astra~6.3 in revising individual passages and proofreading the text.
The authors have independently verified all the proofs in this paper and take full responsibility for its contents.
}
\vspace{2em}

\newpage 
\setcounter{tocdepth}{2}
\tableofcontents
\thispagestyle{empty}

\newpage

\clearpage
\section{Introduction}

On existing and near-term quantum computers, we can only compute for a short time before noise overwhelms the system.
It is therefore natural to ask how much we can accomplish with \emph{constant-depth quantum circuits}, in which the number of layers of one- and two-qubit gates is bounded independently of the system size.
This limits the kinds of entanglement we can create.
For instance, starting from a product state, we cannot prepare a ground state of the toric code~\cite{aharonov2018homological}.

But in practice, we also have fast \emph{classical} computation at our disposal.
Partway through a quantum computation, we can measure some of the qubits and use a classical computer to decide, based on the outcomes, which gates to apply next.
We call circuits that allow this kind of feedback \emph{adaptive}.
\begin{center}
    \input{intermediate-measurements}
\end{center}
With just one round of measurements and classical computation, we can now prepare a ground state of the toric code in constant quantum depth~\cite{piroli2021quantum,verresen2021efficiently}.
Adaptive circuits have even been used to prepare a state with non-Abelian topological order on a trapped-ion quantum computer~\cite{iqbal2024non}.

How much more can we accomplish with each additional round of measurements? One might imagine that each additional round of measurements allows us to prepare increasingly exotic phases of matter.
Indeed, Tantivasadakarn, Vishwanath, and Verresen~\cite{tantivasadakarn2023hierarchy} proposed a hierarchy of topological order based on the number of measurement rounds needed to prepare a state.
They gave protocols for preparing ground states of a large class of models known as \emph{quantum doubles}, which include the toric code and many of its non-Abelian generalizations.
For each of these models, the number of rounds used by their protocol is a constant independent of the system size.
But as we vary the model, this constant can be arbitrarily large.
It is therefore natural to suspect that some of these states require ten rounds of measurements, others a hundred, and so on.
We show that this is not the case!

\begin{center}
    \emph{Three rounds suffice for all of these states.} 
\end{center}

Moreover, the only classical computations we need are \emph{parities}, i.e., sums of subsets of the measurement outcomes modulo two.
We can even perform these preparations using only nearest-neighbor gates on a two-dimensional square lattice, provided we allow global classical feedback, polynomially many ancillary qubits, and the freedom to choose the locations of the output qubits.
We discuss the significance of these assumptions in \Cref{sec:consequences}.

In fact, the reason three rounds suffice has little to do with the particular states we are preparing. The same bound holds for a much more general class of adaptive quantum circuits.  
Here we allow the classical computer to perform any computation in $\TCZ$, the class of constant-depth threshold circuits.

\begin{quote}
    \textbf{Result (Measurement round collapse):} Any constant-depth adaptive quantum circuit with \(\mathsf{TC}^0\) feedback can be simulated exactly in constant quantum depth using at most eight rounds of measurements and parity feedback. Three rounds suffice if we allow exponentially small error.
\end{quote}

Consider, for example, a circuit with a hundred rounds of measurements. We may need the outcomes of each round to decide which gates to apply before we can even perform the next round. Yet we can reproduce the entire computation to exponentially small error by consulting the classical computer just three times.

Our bounds on the number of measurement rounds follow from our main result about a closely related model of quantum computation, the \emph{magic hierarchy}~\cite{parham2025magic}.
A circuit in the magic hierarchy alternates a constant number of times between Clifford circuits of arbitrary depth and constant-depth circuits of arbitrary one- and two-qubit gates.
The $k$th level of the hierarchy consists of circuits with at most $k$ such alternations.
The two types of circuits have complementary strengths.
For instance, a Clifford circuit can prepare a ground state of the toric code, a task we have just seen is impossible in constant depth.
For the seemingly much simpler task of applying a single $T$ gate, the situation is reversed.

Alternating between the two turns out to be surprisingly powerful.
The magic hierarchy captures several other models of constant-depth quantum computation, including $\QACZF$ and the adaptive circuits with $\TCZ$ feedback discussed above~\cite{parham2025magic,takahashi2016collapse}.
But how many alternations do we need to realize the full power of the magic hierarchy?
Parham~\cite[Sec.~1.6]{parham2025magic} asked whether the hierarchy is strict, i.e., whether each additional alternation increases computational power.

In this paper, we show that the magic hierarchy collapses.

\begin{quote}
    \textbf{Main result (MH collapse).}
    Any circuit in the magic hierarchy can be implemented exactly with at most fourteen alternations.
    Six alternations suffice if we allow exponentially small error.
\end{quote}

\noindent Both simulations use polynomially many ancillary qubits, all of which are returned exactly to their initial state $\ket{0}$.
We can even restrict all two-qubit gates to nearest neighbors on a line without introducing a single additional alternation.

\subsection{The magic hierarchy}
We write $\mathsf{C}$ for Clifford circuits of arbitrary depth and $\mathsf{Q}$ for constant-depth circuits of arbitrary one- and two-qubit gates.
Two-qubit gates may act on any pair of qubits.
We use sans serif letters for circuit classes and italics for individual circuits, and list the blocks in the order in which they are applied.
For example, the approximate simulation described above has the form $\mathsf{QCQCQCQ}$.
\begin{center}
    \begin{quantikz}[column sep=0.46cm]
        \lstick{$\ket{\psi}$} & \gate{Q_1}
            & \gate[style={fill=circuitblue!10,draw=circuitblue}]{C_1}
            & \gate{Q_2}
            & \gate[style={fill=circuitblue!10,draw=circuitblue}]{C_2}
            & \gate{Q_3}
            & \gate[style={fill=circuitblue!10,draw=circuitblue}]{C_3}
            & \gate{Q_4} & \qw
    \end{quantikz}
\end{center}
Each of the three shaded Clifford circuits, regardless of its depth, can be implemented in constant quantum depth with a single round of measurements and parity feedback~\cite{raussendorf2003measurement}.
This is where the three rounds of measurements in the introduction come from.

We count one \emph{alternation} each time we switch from one type of block to the other.
The \emph{total $\mathsf{Q}$-depth} is the sum of the depths of the $\mathsf{Q}$ blocks.
Thus the circuit above has six alternations and total $\mathsf{Q}$-depth $d_1+d_2+d_3+d_4$, where $d_i$ is the depth of $Q_i$.

Formally, we work with polynomial-size families of unitary circuits $\{U_n\}_{n\geq 1}$.
We usually suppress the index $n$ and speak of a circuit $U$.
A constant depth bound may depend on the family but must hold for every $n$.

\begin{definition}[Magic hierarchy]
\label{def:magic-hierarchy}
For each integer $k \geq 0$, a circuit family $\{U_n\}$ belongs to the $k$th level $\MH_k$ if there is a constant $d$ such that every $U_n$ admits a decomposition into $\mathsf{C}$ and $\mathsf{Q}$ blocks with at most $k$ alternations and total $\mathsf{Q}$-depth at most $d$.
Either type of block may come first.
The \emph{magic hierarchy} is $\MH \coloneqq \bigcup_{k\geq 0}\MH_k$.
\end{definition}

\paragraph{Simulation.}
We allow the simulating circuit to use additional qubits, called \emph{ancillas}.
We require that these qubits start and end in the state $\ket{0}$.
This is known as \emph{clean computation}.

Let $U_n$ be a circuit on $n$ qubits, including any workspace.
We say that a circuit $V_n$ on $n+a$ qubits \emph{implements} $U_n$ if, for every $n$-qubit state $\ket{\psi}$,
\[
    V_n\bigl(\ket{\psi}\ket{0^a}\bigr)
    = (U_n\ket{\psi})\ket{0^a}.
\]
We write $\mathsf{A}\subseteq\mathsf{B}$ if every circuit family in $\mathsf{A}$ can be implemented by a circuit family in $\mathsf{B}$ using at most $\poly(n)$ ancillas.
If both inclusions hold, we write $\mathsf{A}=\mathsf{B}$.

For approximate simulation, we write $\mathsf{A}\subseteq_\eps\mathsf{B}$ if the same holds except that $V_n$ may implement any $n$-qubit unitary $\widetilde{U}_n$ satisfying
\[
    \norm{\widetilde{U}_n-U_n}_{\mr{op}} \leq \eps(n).
\]
Even in this case, all ancillas must be returned exactly to $\ket{0}$.

\subsection{The collapse}

The definition of $\MH$ allows both the number of alternations $k$ and the total $\mathsf{Q}$-depth $d$ to depend on the circuit family. Our main result is that we can choose $k$ independently of the family.

\begin{theorem}[Collapse of the magic hierarchy]
\label{thm:mh-collapse}
The magic hierarchy collapses to its fourteenth level and,
up to approximation, to its sixth level.
More precisely, for every $\eps=\eps(n)\in(0,1)$ such that
$\log(1/\eps)$ is polynomially bounded in $n$, we have
\[
    \MH = \MH_{14}
    \qquad\text{and}\qquad
    \MH \subseteq_\eps \MH_6.
\]
For a circuit of width $n$ and total $\mathsf{Q}$-depth $d$,
the exact and $\eps$-approximate simulations both have total
$\mathsf{Q}$-depth $O(d)$ and use
\[
    n^{2^{O(d)}}
    \qquad\text{and}\qquad
    \bigl(n+\log(1/\eps)\bigr)^{2^{O(d)}}
\]
ancillas, respectively.

Both simulations admit geometrically local implementations
in which every two-qubit gate acts on adjacent qubits on a line.
Under this locality constraint, the total $\mathsf{Q}$-depth
of each simulation is $2^{O(d)}$, while the bounds on the
number of alternations and ancillas remain unchanged.
\end{theorem}

We defer the geometrically local implementation to \Cref{prop:local-mh}.
For arbitrary connectivity, the theorem follows from two lemmas, both of which concern circuits of constant $T$-depth.

We write $\mathsf{K}$ for the class of Clifford+$T$ circuits of constant $T$-depth, i.e., circuits consisting of $O(1)$ layers of parallel $T$ and $T^\dagger$ gates interleaved with Clifford circuits of arbitrary depth.
Clearly, a circuit of $T$-depth $D$ can be implemented with at most $2D$ alternations.
Our first lemma shows that four alternations suffice, regardless of how large the constant $D$ is.

\begin{restatable}{lemma}{constantTDepthLemma}
\label{lem:k-in-cqcqc}
We have $\mathsf{K} \subseteq \mathsf{CQCQC}$. 
More precisely, any Clifford+$T$ circuit of width $n$ and $T$-depth $D$ can be implemented exactly by three Clifford circuits interleaved with two circuits of depth $O(D)$, using at most $n^{2^{O(D)}}$ ancillas.
\end{restatable}

Our second lemma shows that we can implement any circuit in $\MH$ by inserting just three layers of arbitrary single-qubit gates into a circuit in $\mathsf{K}$.
If we allow exponentially small error, it suffices to add one such layer at the beginning and one at the end.

\begin{lemma}
\label{lem:MH-in-qkqkq}
For $\eps$ as in \Cref{thm:mh-collapse}, we have
\[
    \MH \subseteq \mathsf{CQKQKQC}
    \qquad\text{and}\qquad
    \MH \subseteq_\eps \mathsf{QKQ}.
\]
In both simulations, each $\mathsf{Q}$ block consists of a single layer of single-qubit gates.
In the exact simulation, these gates are diagonal.

If the original circuit has width $n$ and total $\mathsf{Q}$-depth $d$, each $\mathsf{K}$ block has $T$-depth $O(d)$.
The exact and approximate simulations have width $\poly(n,d)$ and $\poly(n,d,\log(1/\eps))$, respectively.
\end{lemma}

\begin{proof}[Proof of \Cref{thm:mh-collapse}]
We simply replace each $\mathsf{K}$ block in \Cref{lem:MH-in-qkqkq} by the $\mathsf{CQCQC}$ circuit of \Cref{lem:k-in-cqcqc}.
For the exact simulation, this gives
\[
    \MH
    \subseteq \mathsf{CQKQKQC}
    \subseteq \mathsf{CQ}\,(\mathsf{CQCQC})\,\mathsf{Q}\,(\mathsf{CQCQC})\,\mathsf{QC}
    \subseteq \MH_{14}.
\]
The resulting circuit has eight Clifford blocks and seven $\mathsf{Q}$ blocks, for a total of fourteen alternations.
The reverse inclusion holds by definition.

For the approximate simulation, the same substitution gives
\[
    \MH
    \subseteq_\eps \mathsf{QKQ}
    \subseteq \mathsf{Q}\,(\mathsf{CQCQC})\,\mathsf{Q}
    \subseteq \MH_6.
\]
Here we have three Clifford blocks and four $\mathsf{Q}$ blocks, for a total of six alternations.

In both cases, replacing a $\mathsf{K}$ block of width $w$ and $T$-depth $O(d)$ adds $O(d)$ to the total $\mathsf{Q}$-depth and uses at most $w^{2^{O(d)}}$ additional ancillas.
Substituting the width bounds from \Cref{lem:MH-in-qkqkq} gives the claimed bounds.
\end{proof}

\subsection{Consequences}\label{sec:consequences}

\paragraph{Adaptive quantum circuits.} \label{sec:adaptive-circuits}
Let us return to the question of how many rounds of measurements we need in a constant-depth quantum circuit.
Buhrman et al.~\cite[Sec.~3.6]{buhrman2024state} ask a closely related question for state preparation with logarithmic-depth classical feedback.
Here we allow arbitrary quantum inputs and take the classical feedback to be in $\TCZ$.
In each round, we measure a subset of the qubits and use a $\TCZ$ circuit to determine, based on all the outcomes so far, which gates to apply next.\footnote{We assume that the wiring of the quantum circuit is fixed in advance and that at each location we choose among a constant number of gates, one of which may be the identity.}

One might expect that to consult the classical computer fewer times, we would have to ask it to do more each time.
In fact, we can ask it to do considerably less.

\begin{corollary}
\label{cor:adaptive-rounds}
Any constant-depth adaptive quantum circuit with $\TCZ$ feedback can be simulated exactly with at most eight rounds of intermediate measurements.
For $\eps$ as in \Cref{thm:mh-collapse}, three rounds suffice to achieve error at most $\eps$ in trace distance on the joint state of the output and any reference system.
Both simulations have constant quantum depth, and each round of classical feedback consists of a single layer of parity gates.
\end{corollary}

\begin{proof}
We first defer all the measurements, storing each outcome coherently in a fresh qubit.
By a result of Takahashi and Tani~\cite{takahashi2016collapse}, threshold gates can be implemented exactly in constant depth with unbounded fanout.
Since fanout is Clifford, we can evaluate each $\TCZ$ circuit coherently in $\MH$.
Whenever a control bit is needed at several locations, we fan it out so that we can apply all the selected gates in parallel.
Since there are only constantly many rounds, the resulting circuit belongs to $\MH$.

By the proof of \Cref{thm:mh-collapse}, the exact simulation uses eight Clifford blocks and the approximate simulation uses three.
It therefore suffices to show how to implement a Clifford circuit in constant depth using one round of intermediate measurements and parity feedforward.

This follows from gate teleportation~\cite{gottesman1999teleportation}.
For each elementary gate, prepare a Bell pair for each of its input wires and apply the gate to one half of each pair.
All of these preparations are disjoint, so they can be done in parallel.
We then connect the gates along the wires of the original circuit by performing all the Bell measurements simultaneously.
Since Clifford gates conjugate Paulis to Paulis, we can defer all the Pauli corrections to the end of the circuit, where the required $X$ and $Z$ corrections are determined by parities of the measurement outcomes.

Finally, discard the registers used to store the measurement outcomes and the classical computation.
The operator norm bound implies a trace distance of at most $\eps$ for every input, even in the presence of a reference system, and discarding registers cannot increase this distance.
\end{proof}

\paragraph{Hierarchy of topological order.}
Let us return to the quantum double models discussed in the introduction.
For each finite group $G$, Kitaev~\cite{kitaev2003fault} introduced a two-dimensional quantum spin model $D(G)$ whose Hamiltonian is a sum of commuting local projectors.
The simplest nontrivial example, $D(\ZZ_2)$, is the toric code. A question of interest in condensed matter physics is how the complexity of preparing a ground state of $D(G)$ depends on the algebraic structure of $G$.\footnote{A ground state of $D(G)$ has a particularly simple description.
Place a $|G|$-dimensional qudit on each edge of a square lattice, with computational basis states indexed by elements of $G$.
Any labeling of the vertices by group elements $g_v \in G$ induces a labeling of the edges by assigning $g_u^{-1}g_v$ to each oriented edge $(u,v)$.
The uniform superposition over all such edge labelings is a ground state of $D(G)$.}

For any finite solvable group $G$, Tantivasadakarn, Vishwanath, and Verresen~\cite{tantivasadakarn2023hierarchy} gave an adaptive protocol to prepare a ground state of $D(G)$, where the number of rounds in their protocol is precisely the \emph{derived length} of $G$.
This quantity is finite if and only if $G$ is solvable and, informally, measures how far $G$ is from being Abelian.\footnote{For related work on adaptive state preparation and the classification of topological order, see~\cite{bravyi2022adaptive,li2023symmetry,gunn2025phases,ren2025efficient}.}

The correspondence between the algebraic structure of the group and the number of measurement rounds in this construction is suggestive.
Since finite solvable groups can have arbitrarily large derived length, one might expect the minimum number of rounds needed to prepare their quantum doubles to be unbounded as well.
Indeed, the intuition that each additional round of measurements gives rise to new topological orders has come up repeatedly in our conversations with condensed matter physicists.

Our results challenge this intuition. We show that a universal constant number of rounds suffices, provided we allow polynomially many ancillas and the freedom to choose the locations of the output qubits.\footnote{For related questions about the minimum number of rounds needed to prepare a given topologically ordered state, see~\cite[Sec.~VII]{tantivasadakarn2023hierarchy} and~\cite[Sec.~IV]{ren2025efficient}.}

\begin{corollary}
\label{cor:quantum-double}
For every fixed finite solvable group $G$, we can prepare a ground state of the quantum double model $D(G)$ exactly with at most eight rounds of intermediate measurements.
For $\eps$ as in \Cref{thm:mh-collapse}, three rounds suffice to prepare a state within trace distance $\eps$ of this ground state.
Both preparations have constant quantum depth and use only parity feedback.
\end{corollary}

\begin{proof}
By the proof of \Cref{cor:adaptive-rounds}, it suffices to show that we can prepare a ground state of $D(G)$ in $\MH$.
For fixed $G$, the preparation of Sheffer, Berg, and Stern~\cite[Secs.~I and~IV]{sheffer2025preparing} consists of a constant number of alternations between constant-depth circuits and products of $\CZ$ gates.
Since each such product is Clifford, the result follows.
\end{proof}

There are two important caveats to interpreting this result from a condensed matter perspective.
First, our construction makes extensive use of ancillary qubits. While polynomially many ancillas are standard in computational complexity, a more physically natural restriction might be to allow only a constant number of ancillas per lattice site.

Second, although our construction can be made geometrically local, the geometry of the preparation circuit differs from that of the underlying quantum double model.
In particular, the construction of \Cref{cor:local-adaptive-rounds} uses nearest-neighbor gates on a two-dimensional square lattice and global parity feedback, but the final state resides on a \emph{single line} of qubits along its boundary.
Consequently, spins that are neighbors in the original quantum double model may be arbitrarily far apart in the preparation circuit.

It remains an open question whether the number of measurement rounds can still be bounded independently of $G$ if we require the preparation to respect the geometry of the underlying system and allow only linearly many ancillas.

\paragraph{No depth hierarchy for $\QTCZ$.} 
Our next result concerns \emph{depth hierarchies}, the question of whether greater depth in a given circuit model translates into greater computational power.
In a series of classic results, Sipser, Yao, and H{\aa}stad~\cite{sipser1983borel,yao1985separating,hastad1986almost} showed that, for every constant $d \geq 1$, there are Boolean functions computable by linear-size $\ACZ$ circuits of depth $d+1$ that require exponential size at depth $d$.
Even if we equip the shallower circuits with unbounded fan-in parity gates, we can still obtain a superpolynomial separation~\cite{limaye2021fixed}.
Thus, both $\ACZ$ and $\ACZ[2]$ admit strict depth hierarchies.

Whether $\TCZ$ admits a strict depth hierarchy is a longstanding open question in circuit complexity.
It has long been conjectured that the hierarchy does not collapse~\cite{allender1993counting}.
Proving this conjecture would, in particular, separate $\TCZ$ from $\NCo$~\cite[Sec.~1]{mereghetti2000threshold}.

It is natural to ask similar questions in quantum circuit complexity.
For $\QNCZ$, the class of constant-depth quantum circuits of one- and two-qubit gates, a strict depth hierarchy is easy to see.
Now consider $\mathsf{QTC}^0$, the quantum analogue of $\TCZ$, in which we additionally allow unbounded fan-in threshold gates.
Given what we know about $\QNCZ$ and what we conjecture about $\TCZ$, one might expect $\mathsf{QTC}^0$ to admit a strict depth hierarchy as well.
Surprisingly, we show that the depth hierarchy for $\mathsf{QTC}^0$ collapses.

It is known that $\mathsf{QTC}^0 = \MH$~\cite{parham2025magic,takahashi2016collapse,grier2026qac}.
However, a collapse of the depth hierarchy does not immediately follow from \Cref{thm:mh-collapse}.
Although we have bounded the number of alternations by a universal constant, the total $\mathsf{Q}$-depth may still depend on the circuit family.
It turns out that at the cost of a few more alternations, we can bound both by universal constants.

\begin{restatable}{lemma}{elevenDiagonalLayersLemma}
\label{lem:eleven-diagonal-layers}
Any circuit in $\MH$ can be implemented exactly using at most eleven layers of single-qubit diagonal gates interleaved with Clifford circuits of arbitrary depth.
\end{restatable}

\Cref{lem:eleven-diagonal-layers} follows from a refinement of \cref{lem:k-in-cqcqc}, which we show in \cref{sec:compress}.

\begin{corollary}
\label{cor:depth-hierarchy}
There exists a universal constant $h$ such that every circuit family in $\mathsf{QTC}^0$ can be implemented exactly by a family of $\mathsf{QTC}^0$ circuits of depth at most $h$ using polynomially many clean ancillas.
\end{corollary}

\begin{proof}
With unbounded fanout, any Clifford circuit can be implemented exactly in depth bounded by an absolute constant~\cite[proof of Prop.~1.4]{parham2025magic}.
Moreover, Grier, Morris, and Wu~\cite[Cor.~4]{grier2026qac} showed that unbounded fanout can itself be implemented exactly in constant depth using threshold gates.
Thus, there is an absolute constant $c$ such that any Clifford circuit can be implemented in $\mathsf{QTC}^0$ in depth at most $c$.
Since the circuit in \Cref{lem:eleven-diagonal-layers} has at most twelve Clifford blocks, we can take $h=12c+11$.
\end{proof}

The same argument gives a collapse of the depth hierarchies for $\QNCZF$ and $\QACZF$.
Indeed, both classes coincide with $\MH$~\cite{parham2025magic,takahashi2016collapse} and allow unbounded fanout as an elementary gate.

\paragraph{Classical circuit lower bounds.}
Building on work of Rosenthal~\cite{rosenthal2024efficient},
Parham~\cite[Thm.~1.14]{parham2025magic} showed how to turn lower bounds
for quantum state preparation in the magic hierarchy into lower bounds
for classical threshold circuits.
In particular, to obtain an explicit lower bound against depth-$d$
threshold circuits, it suffices to exhibit an explicit family of states
that cannot be prepared to inverse-polynomial error in $\MH_{8d+30}$.
Thus, even for depth $2$, this approach calls for a lower bound against
circuits with $46$ alternations.

We show that a lower bound against circuits with just \emph{six} alternations suffices to obtain a lower bound against \emph{all} of $\TCZ$.

\begin{corollary}
Suppose there exists an explicit family of quantum states that cannot be prepared in $\MH_6$ to within inverse-polynomial trace distance, even allowing polynomially many ancillary qubits to be discarded. Then there exists an explicit Boolean function outside $\TCZ$.
\end{corollary}

\begin{proof}
Let $\{f_n\}$ be the family of Boolean functions associated with these states in~\cite[Thm.~1.14]{parham2025magic}.
If $\{f_n\}$ were computable by polynomial-size threshold circuits of some constant depth $d$, then Parham's construction would give a preparation of these states in $\MH_{8d+30}$ to exponentially small error.
By \Cref{thm:mh-collapse}, we could therefore prepare them in $\MH_6$ to exponentially small error as well, a contradiction.
\end{proof}

One might hope that restricting our attention to circuits with just six alternations makes such lower bounds considerably more approachable. 
Unfortunately, the same result that allows us to make this restriction also brings the natural proofs barrier of Li and Parham~\cite{li2026natural} down to the sixth level. 

Indeed, by \cref{thm:mh-collapse}, any property of quantum states that rules out preparation to inverse-polynomial error in $\MH_6$ also rules out preparation to exponentially small error in all of $\MH$. 
Under the assumption that $\TCZ$ contains classically subexponentially secure pseudorandom functions, Li and Parham showed that no \emph{natural} property of quantum states can do the latter. 

\subsection{Concurrent work and further consequences}
In independent and concurrent work, Folkertsma and Speelman posted two papers~\cite{folkertsma2026shallow,folkertsma2026qnc} culminating in the breakthrough result $\QNCZF = \QNCo$.
They showed that, with unbounded fanout, a universal constant number of layers suffices to implement any logarithmic-depth quantum circuit exactly.
Since $\MH = \QNCZF$ and fanout is Clifford, this also implies an exact collapse of the magic hierarchy.
Several of the consequences discussed above also follow from their work.

For the applications we have in mind, however, it matters \emph{how far} the magic hierarchy collapses.
Recall, for instance, that in our simulation of adaptive quantum circuits, each Clifford block costs us one round of measurements.
Combining their results with ours gives considerably sharper bounds on both the number of alternations and the number of measurement rounds.

\paragraph{The magic hierarchy.}
We can improve the exact collapse from the fourteenth to the twelfth level, giving
\[
    \QNCo = \MH = \MH_{12}
    \qquad\text{and}\qquad
    \QNCo \subseteq_\eps \MH_6,
\]
for $\eps$ as in \Cref{thm:mh-collapse}.
The key observation is that, using their compression theorem, we can use product states for phase kickback even in our exact simulation.
This eliminates the two outer Clifford circuits in \Cref{lem:MH-in-qkqkq}, giving $\MH \subseteq \mathsf{QKQKQ}$.

\paragraph{Adaptive quantum circuits.}
We can strengthen \Cref{cor:adaptive-rounds} in two ways.
First, we can allow the classical feedback to be in $\NCo$.
Second, we can reduce the number of measurement rounds in the exact simulation from eight to six.
Three rounds still suffice for exponentially small error, and both simulations require only parity feedback.

\paragraph{Quantum doubles.}
Folkertsma and Speelman~\cite[Cor.~10.5]{folkertsma2026qnc} showed how to prepare a ground state of $D(G)$ in $\QNCZF$ for \emph{every} fixed finite group $G$.
In fact, their preparation consists of a constant-depth circuit followed by a logarithmic-depth classical reversible circuit.
By their compression theorem~\cite[Thm.~1.2]{folkertsma2026qnc}, the latter can be implemented in $\mathsf{K}$.
Thus, by \Cref{lem:k-in-cqcqc}, the entire preparation lies in $\mathsf{QCQCQC}$.
Consequently, three rounds of measurements and parity feedback suffice to prepare these states \emph{exactly}.

\subsection{Main ideas}

\subsubsection{\texorpdfstring{$T$}{T}-depth compression}
Why do four alternations suffice for any constant $T$-depth circuit as in \Cref{lem:k-in-cqcqc}, regardless of the number of $T$ layers? Below we provide some exposition to highlight the two main technical tools used in the proof. 

We can easily use teleportation to compress a Clifford circuit to constant depth up to Pauli errors because the Pauli errors incurred from teleportation can be commuted through the Clifford circuit to the end. But once we have $T$ gates, the Pauli errors can no longer simply be pushed through to the end of the circuit. 
An $X$ error passing through a $T$ gate picks up an extra phase gate $S$, since $TX\propto SXT$.
Whether we need to apply $S^{-1}$ is given by a parity of earlier measurement outcomes. Computing this parity and then applying a controlled $S^{-1}$ would cost us a new alternation at each $T$ layer. Rather than explicitly computing this parity and then doing the controlled correction, we use a teleportation gadget to teleport the state through a network such that in the end the potential $S$ error has been removed, at the cost of a slightly more complicated remaining Pauli error. 

\paragraph{Teleporting through a switch network.}
Imagine two rails, labeled 0 and 1, with a switch for each of the bits $x_1,\ldots,x_m$.
Switch $i$ crosses the rails if $x_i=1$ and leaves them straight otherwise.
Starting on rail 0, we reach rail $x_1\oplus\cdots\oplus x_i$ after switch $i$.
So we place a fixed $S^{-1}$ on rail 1 after the last switch and repeat the switches in reverse order.
A qubit sent through this network returns to rail 0, having passed through $S^{-1}$ precisely when the parity is odd.
\begin{center}
    \input{parity-switch-network}
\end{center}
Do we have to go through the switches one at a time?
If we implement each switch by teleportation using fresh Bell pairs, $x_i$ simply tells us which qubits to measure together, straight across or crosswise.
These pairs are disjoint, so we can \emph{teleport through all $2m$ switches in one round} of Bell measurements, up to Pauli errors.

This routing idea comes from the \emph{garden-hose model} of Buhrman et al.~\cite{buhrman2013gardenhose}.
Speelman~\cite[Lemma~4]{speelman2016instantaneous} used it to remove conditional $S$ gates in non-local quantum computation, and Girish et al.~\cite[Lemma~16]{girish2026newbounds} extended the construction to multiple parties.
In concurrent work, Folkertsma and Speelman~\cite[Sec.~3.4]{folkertsma2026shallow} use a closely related two-rail gadget to reduce circuit depth.

The earlier outcomes now determine the path and hence which new outcomes contribute to the Pauli errors.
The next correction may therefore depend on a higher-degree polynomial over $\FF_2$.
We extend the switch network to handle any such polynomial and show that its degree grows by at most a constant factor per $T$ layer.

\paragraph{Parallelizing controls and targets.}
A single outcome may set many switches.
When we implement the switches coherently, the same qubit may control many Toffoli gates in one round and be the target of many more in later rounds.
How can we parallelize each round with a single encoding?

To target a bit many times in parallel, encode it as the parity of several bits.
Flipping any one of them flips the encoded bit, so we can give each gate a different target.
For controls, a repetition code lets us give each gate its own copy of the bit.
The \emph{quantum parity code}~\cite{ewert2016ultrafast} combines the two ideas by repeating each bit of the parity encoding.
For example,
\[
    \ket{a}\ \longmapsto\
    \frac{1}{2}\sum_{a_1\oplus a_2\oplus a_3=a}
    \left|\begin{matrix}
        a_1 & a_1 & a_1 \\
        a_2 & a_2 & a_2 \\
        a_3 & a_3 & a_3
    \end{matrix}\right\rangle.
\]
Every column has parity $a$, and flipping any row toggles $a$.
The key observation for Toffoli gates is that the product of two parities is the parity of all pairwise products.
We can therefore give each product its own target row and draw the controls from distinct columns.
This lets us encode once, perform all the Toffoli rounds in a single $\mathsf{Q}$ block, and decode once.

\subsubsection{Reduction to $T$-depth}

Let us now turn to \Cref{lem:MH-in-qkqkq}.
To illustrate the main ideas, we sketch a simpler simulation that gives $\MH \subseteq_\eps \mathsf{CQKQC}$ for $\eps = 1/\poly(n)$.

We first argue that it suffices to consider circuits in $\MH$ in which each $\mathsf{Q}$ block consists of a single layer of single-qubit $Z$-rotations.
Indeed, by the Euler decomposition, any single-qubit gate $u$ can be written, up to a global phase, as
\begin{center}
    \begin{quantikz}[row sep={0.78cm,between origins}, column sep=0.38cm, align equals at=1]
        & \gate{u} & \qw
    \end{quantikz}
    \qquad$\propto$\qquad
    \begin{quantikz}[row sep={0.78cm,between origins}, column sep=0.38cm, align equals at=1]
        & \gate{e^{i\alpha Z}} & \gate{H} & \gate{e^{i\beta Z}} & \gate{H} & \gate{e^{i\delta Z}} & \qw
    \end{quantikz}
\end{center}
Moreover, any two-qubit gate can be implemented using a constant number of single-qubit gates and $\CNOT$s.
Applying these decompositions in parallel within each layer gives the desired form.

Since Clifford circuits do not contribute to the $T$-depth, our task is to approximately implement these $Z$-rotations in constant $T$-depth.
The idea is to encode the angle of each rotation in an ancilla state.
Although the rotations themselves may have to be applied in a particular order, we can prepare all of these ancilla states in parallel at the very beginning of the computation.

\paragraph{Phase kickback.}
Let us focus on a single rotation $e^{i\theta Z}$, which, up to a global phase, is simply the gate $\diag(1,e^{-2i\theta})$.
Suppose we had an eigenstate $\ket{\chi}$ of some unitary $V$ with eigenvalue $\lambda$ close to $e^{-2i\theta}$.
Then, by applying $V$ controlled on the data qubit, we could kick the phase $\lambda$ back onto the data qubit while leaving $\ket{\chi}$ unchanged.
\begin{center}
    \begin{quantikz}[row sep={0.78cm,between origins}, column sep=0.42cm, align equals at=1.5]
        \lstick{$a\ket{0}+b\ket{1}$} & \ctrl{1} & \qw \rstick{$a\ket{0}+\lambda b\ket{1}$} \\
        \lstick{$\ket{\chi}$}        & \gate{V} & \qw \rstick{$\ket{\chi}$}
    \end{quantikz}
\end{center}
We would like $V$ to have eigenvalues densely spaced around the unit circle and its controlled version to have constant $T$-depth.
A particularly simple choice of $V$ satisfies both requirements.

\paragraph{The cyclic shift.}
Let $V$ cyclically shift $M$ qubits one position to the left.
Its eigenvalues are precisely the $M$th roots of unity.
To see this, let $\ket{1_j}$ denote the computational basis state with a single $1$ in position $j$.
For any $\lambda$ satisfying $\lambda^M=1$, consider the state
\[
    \ket{\chi} = \frac{1}{\sqrt{M}}\sum_{j=0}^{M-1}
    \lambda^j \ket{1_j}.
\]
Since the cyclic shift takes $\ket{1_j}$ to $\ket{1_{(j-1)\bmod M}}$, it simply multiplies this state by $\lambda$.
Thus, by taking $M$ sufficiently large, we can approximate any desired phase to arbitrary precision.

Crucially, the controlled cyclic shift has $T$-depth just $2$, regardless of $M$.
Indeed, to cyclically shift $M$ qubits one position to the left, first reverse the order of all $M$ qubits and then reverse the order of the first $M-1$ qubits.
Each reversal is a single layer of disjoint $\mr{SWAP}$ gates.
By fanning out the control qubit using $\CNOT$s and observing that a controlled-$\mr{SWAP}$ gate has $T$-depth $1$, we obtain the desired implementation.

It remains to prepare the eigenstates $\ket{\chi}$.
We show that the eigenstates for \emph{every} rotation can be prepared in parallel in $\mathsf{CQC}$.
Given these states, each layer of rotations has $T$-depth $2$, so the entire computation has constant $T$-depth.
Since phase kickback leaves the eigenstates unchanged, we can uncompute them all at the very end.
This gives
\[
    \MH \subseteq_\eps
    \underbrace{\mathsf{CQC}}_{\text{preparation}}\,
    \underbrace{\mathsf{K}}_{\text{computation}}\,
    \underbrace{\mathsf{CQC}}_{\text{uncomputation}}
    = \mathsf{CQKQC},
\]
where we absorb the two inner Clifford circuits into the $\mathsf{K}$ block.

Finally, if there are $m$ rotations in total, rounding each desired phase to the nearest $M$th root of unity incurs an overall error of at most $\pi m/M$.
Thus, $M=O(m/\eps)$ suffices, giving a polynomial-size simulation for inverse-polynomial error.

\medskip

{
\noindent
\textbf{Acknowledgments.} We would like to thank Henry Yuen for helpful conversations. We also thank Rahul Sahay for discussions that clarified the physical intuition behind the complexity of preparing ground states of quantum double models.
S.G. is supported by a Herman Goldstine Memorial Postdoctoral Fellowship. 
}

\section{Proof of \autoref{lem:k-in-cqcqc}: compressing \texorpdfstring{$T$}{T}-depth}
\label{sec:compress}

\subsection{Overview of the proof}
We begin by recalling \emph{teleportation}. 
For a single-qubit state $\ket{\psi}$ and a Bell pair $\ket{\Phi^+} = \frac{1}{\sqrt{2}}(\ket{00} + \ket{11})$, we can teleport $\ket{\psi}$ to the second qubit of the Bell pair by performing a Bell measurement on the first two qubits. The top and middle wires give measurement outcomes $z$ and $x$, respectively, and the output state is $X^x Z^z\ket{\psi}$ up to global phase.

\begin{center}
\begin{quantikz}[row sep={0.78cm,between origins}, column sep=0.38cm, align equals at=2]
        \lstick{$\ket{\psi}$} & \qw      & \ctrl{1} & \gate{H} & \meter{} & \setwiretype{c}\rstick{$z$} \\
        \makeebit{} & \qw & \targ{} & \qw & \meter{} & \setwiretype{c}\rstick{$x$} \\
        {}                    & \qw      & \qw      & \qw      & \qw      & \rstick{$X^x Z^z\ket{\psi}$}
    \end{quantikz}
    \qquad$\equiv$\qquad
    \begin{quantikz}[
        row sep={0.78cm,between origins}, column sep=0.38cm, align equals at=2,
        execute at end picture={
            \draw[feedback wire] (bellreadout.center)
                -- ++(0.22,0.17) -- ++(0.38,0) node[right] {$z$};
            \draw[feedback wire] (bellreadout.center)
                -- ++(0.22,-0.17) -- ++(0.38,0) node[right] {$x$};
        }]
        \lstick{$\ket{\psi}$} & \qw &
            \makeebit[angle=45,label style={name=bellreadout,inner sep=0pt,
                outer sep=0pt}]{} & \setwiretype{n} \\
        \makeebit{} & \gate{X^x Z^z} & \qw & \setwiretype{n} \\
        {}          & \qw & \qw & \rstick{$X^x Z^z\ket{\psi}$}
    \end{quantikz}
\end{center}

Each time we teleport the state we have a Pauli error that is introduced, determined by the measurement outcomes. For an $n$-qubit state, we can teleport each qubit in parallel.

We can use gate teleportation~\cite{gottesman1999teleportation} to parallelize our circuit. Let $x_k, z_k\in \zo^n$ denote the measurement outcomes from the $k$th teleportation, and write $P_k=X^{x_k}Z^{z_k}=\bigotimes_{i=1}^n X^{x_{k,i}}Z^{z_{k,i}}$ for the corresponding Pauli error. 

\begin{center}
    \begin{quantikz}[row sep={0.7cm,between origins}, column sep=0.38cm]
        & \qwbundle{n}        & \ctrl{1} & \gate{H} & \meter{} & \setwiretype{c}\rstick{$z_1$} \\
        \makeebit{}           & \qwbundle{n}        & \targ{}  & \qw      & \meter{} & \setwiretype{c}\rstick{$x_1$} \\
        {}                    & \gate{U_1} & \ctrl{1} & \gate{H} & \meter{} & \setwiretype{c}\rstick{$z_2$} \\
        \makeebit{}           & \qwbundle{n}        & \targ{}  & \qw      & \meter{} & \setwiretype{c}\rstick{$x_2$} \\
        {}                    & \gate{U_2} & \ctrl{1} & \gate{H} & \meter{} & \setwiretype{c}\rstick{$z_3$} \\
        \makeebit{}           & \qwbundle{n}        & \targ{}  & \qw      & \meter{} & \setwiretype{c}\rstick{$x_3$} \\
        {}                    & \gate{U_3} & \qw      & \qw      & \qw      &
    \end{quantikz}
    \ \ \  = \ \ \ 
    \begin{quantikz}[column sep=0.25cm]
        & \gate{P_1} & \gate{U_1} & \gate{P_2} & \gate{U_2} & \gate{P_3} & \gate{U_3} & \qw
    \end{quantikz}
\end{center}
In the case where the $U_k$ are Clifford gates, we can commute all Pauli errors to the end of the circuit. The resulting Pauli error is determined by linear functions $f, g:\zo^{6n} \to \zo^n$ of the measurement outcomes $m = (x_1, z_1, x_2, z_2, x_3, z_3)$.
\begin{center}
    \begin{quantikz}[column sep=0.38cm, align equals at=1]
        {} & \gate{C_1} & \gate{C_2} & \gate{C_3} & \gate{X^{f(m)}Z^{g(m)}} & \qw
    \end{quantikz}
\end{center}
This holds for any number of Clifford layers, which allows us to implement the entire circuit in one measurement round, up to Pauli corrections that require computing parities of the measurement outcomes.

But we would like to be able to compress circuits that also have a few layers of $T$ gates. The difficulty with introducting $T$ gates is that commuting a Pauli error through a $T$ gate may introduce an additional phase gate $S = \diag(1, i)$. In particular,
\begin{align}
    TZ = ZT, \qquad TX \propto S X T.
\end{align}
Now suppose we have a single-qubit state $\ket{\psi}$ up to some Pauli errors: $X^a Z^b \ket \psi$ for some $a,b\in\zo$. If we apply a $T$ gate to this state it becomes
\begin{align}
    T X^a Z^b \ket{\psi} \propto S^a X^a Z^b T \ket{\psi}
\end{align}

So if we just correct the $S$ errors as they come up, we can still push the remaining Pauli corrections to the end of the circuit. Now, after teleporting a state $\ket{\psi}$ through a Clifford circuit $C$ and a $T$ gate on qubit $i$, getting measurement outcomes $m$, the resulting state is
\begin{align}
    T_i C X^{m_x} Z^{m_z} \ket{\psi} \propto S_i^{f_i(m)} X^{f(m)} Z^{g(m)}T_i C \ket{\psi}.
\end{align}
Here $f(m)$ and $g(m)$ are linear functions over $\FF_2$ of the measurement outcomes $m = (m_x, m_z)$ that describe how the Clifford circuit $C$ acts on Pauli operators: $C X^{m_x} Z^{m_z} C^\dagger \propto X^{f(m_x,m_z)} Z^{g(m_x,m_z)}$. So we just need to compute $f_i(m)$ and apply $S_i^{-1}$ if $f_i(m)=1$ so that the only remaining error is $X^{f(m)} Z^{g(m)}$ which we keep track of and push to the end of the circuit. We continue doing this for each additional $T$ gate.

\begin{center}
    \tikzset{
        bell outcome/.style={circle,fill=black,inner sep=1.7pt,outer sep=0pt,anchor=center},
        classical input/.style={feedback wire,-{Latex[length=1.7mm,width=1.9mm]}},
        parity gate/.style={circle,draw,thick,fill=white,minimum size=6.4mm,inner sep=0.6pt,font=\footnotesize},
        circuit block/.style={rounded corners=2mm,draw=#1!75,fill=#1!9,
                              line width=0.55pt,inner sep=1.6mm}
    }
    \begin{quantikz}[row sep={0.9cm,between origins}, column sep=0.65cm,
        execute at end picture={
            \node[parity gate] (f1) at ([xshift=-5.8mm,yshift=-6.3mm]si.center |- bellone.center)
                {$f_{1,i}$};
            \node[parity gate] (f2) at ([xshift=-5.8mm,yshift=-6.3mm]sj.center |- belltwo.center)
                {$f_{2,j}$};
            \begin{pgfonlayer}{background}
                \node[circuit block=circuitblue,fit={(pairone)(pairtwo)(tr)(ti)(tj)}] (prep) {};
                \node[circuit block=circuitorange,fit=(f1)(si)] (firstcorrection) {};
                \node[circuit block=circuitorange,fit=(f2)(sj)] (secondcorrection) {};
            \end{pgfonlayer}
            \coordinate (tap) at (f1.center |- bellone.center);
            \draw[classical input] (bellone.east) -- node[above] {$m_1$} (tap)
                -| (f2.north);
            \draw[classical input] (tap) -- (f1.north);
            \fill (tap) circle[radius=1.4pt];
            \draw[classical input] (belltwo.east) -- node[above] {$m_2$}
                ([xshift=-2.6mm]f2.west |- belltwo.center) |- (f2.west);
            \draw[feedback wire] (f1.east) -| (si.north);
            \draw[feedback wire] (f2.east) -| (sj.north);
            \node[below=1mm,font=\small,text=circuitblue!75!black] at (prep.south |- secondcorrection.south)
                {\strut Resource preparation};
            \node[below=1mm,font=\small,text=circuitorange!70!black]
                at ($(firstcorrection.south |- secondcorrection.south)!0.5!(secondcorrection.south)$)
                {\strut Adaptive $S$ corrections};
        }]
        \lstick{$\ket{\psi}$} & \gate{C_1} & \gate[style={alias=tr}]{T_r}
            & \makeebit[angle=45,label style={bell outcome,name=bellone}]{} & \setwiretype{n} \\
        \makeebit[label style={name=pairone,inner sep=0pt}]{}
            & \qwbundle{n} & \qw & \qw & \setwiretype{n} \\
        {} & \gate{C_2} & \gate[style={alias=ti}]{T_i} & \qw & \qw & \qw
            & \gate[style={alias=si}]{S_i^{-1}}
            & \makeebit[angle=45,label style={bell outcome,name=belltwo}]{} & \setwiretype{n} \\
        \makeebit[label style={name=pairtwo,inner sep=0pt}]{}
            & \qwbundle{n} & \qw & \qw & \qw & \qw & \qw & \qw & \setwiretype{n} \\
        {} & \gate{C_3} & \gate[style={alias=tj}]{T_j} & \qw & \qw & \qw & \qw & \qw & \qw & \qw
            & \gate[style={alias=sj}]{S_j^{-1}}
            & \qw\rstick{$X^{f_2(m)}Z^{g_2(m)}\,U\ket{\psi}$}
    \end{quantikz}
\end{center}

Here $U=T_j C_3 T_i C_2 T_r C_1$ is an $n$-qubit circuit with three $T$ gates. Each dotted cap denotes a Bell measurement with outcome $m_k=(x_k,z_k)$ and Pauli byproduct $X^{x_k}Z^{z_k}$. 
We write $f_{k,i}$ and $g_{k,i}$ for the $i$th coordinates of $f_k$ and $g_k$, respectively. The two $S^{-1}$ gates are controlled by $f_{1,i}(m_1)$ and $f_{2,j}(m_1,m_2)$, respectively. With these direct corrections, the final Pauli corrections are linear functions of the measurement outcomes. The difficulty is that this is inherently sequential. We need to do the first correction before we can obtain $m_2$. We can compute each function $f_k$ as a parity, which is a Clifford computation, but a controlled $S^{-1}$ gate is not Clifford. Repeating this procedure for $D$ layers gives $O(D)$ alternations.

We show that we can make the number of alternations independent of $D$. We divide the computation into three parts.
\begin{enumerate}
    \item \textbf{Resource preparation ($\mathsf{CQ}$).} We prepare the Bell pairs and apply the Clifford layers in order. Each $T$ gate is followed by a teleportation to a fresh wire, so all the $T$ gates act on distinct qubits and can be applied in parallel.
    \item \textbf{Conditional Bell measurements ($\mathsf{CQC}$).} Rather than computing $f_{k, i}$ directly to determine whether to apply an $S^{-1}$ gate, we do a sequence of teleportations conditioned on measurement outcomes such that if $f_{k,i}(m) = 1$ then the state is teleported through an $S^{-1}$ gate. These teleportations can be performed in parallel, and each depends on one measurement outcome.

    Now the resulting circuit is still not constant-depth, but we implement these rounds coherently by rewriting the circuit in terms of Toffoli gates and show that we can parallelize these gates if we encode our qubits in a quantum parity code.
    \item \textbf{Final corrections ($\mathsf{CQC}$).} We show that the remaining Pauli errors and relative phases are determined by bounded-degree polynomials of the measurement outcomes. We show how to correct such errors and return all ancillas to $\ket{0}$.
\end{enumerate}
Combining these three parts gives a circuit of the form $\mathsf{CQCQCQC}$. 
Finally, we show how to incorporate the $T$ gates from resource preparation into the $\mathsf{Q}$ circuit for the conditional Bell measurements, giving the desired $\mathsf{CQCQC}$ circuit.
\subsection{Conditional \texorpdfstring{$S$}{S} corrections via adaptive teleportation}

Our construction is adapted from a technique of Speelman~\cite[Lemma~4]{speelman2016instantaneous}, who used the garden-hose model of Buhrman et al.~\cite{buhrman2013gardenhose} to remove conditional $S$ gates in non-local quantum computation. For our purposes, we will need to ensure that each Bell measurement pairing depends on at most one previous measurement outcome and that the resulting Pauli errors are described by low-degree polynomials.

Consider the first correction in the example above. We would like to apply $S_i^{-1}$ precisely when $f_{1,i}(m_1)=1$. We can do this by choosing how to teleport qubit $i$ into the next layer. The price is an additional Pauli error whose exponents may now be nonlinear in the measurement outcomes. We first illustrate the idea for the parity $a\oplus b$ and then for the product $ab$.

We focus on a single qubit, which may be entangled with the rest of the register. Suppose we have the state $S^{a\oplus b}\ket{\psi}$, and we would like to remove the $S$ gate given bits $a,b$. We arrange two sequences of Bell pairs as rails 0 and 1. The $S^{-1}$ gate is fixed on rail 1 in the middle of the network. The state starts on rail 0. At the first switch, the Bell measurements connect the rails straight across if $a=0$ and cross them if $a=1$. This takes the state to rail $a$. Repeating the switch with $b$ takes it to rail $a\oplus b$, so the state encounters the $S^{-1}$ exactly when $a\oplus b=1$. On the return path we use fresh Bell pairs and the same switch settings in reverse order, first $b$ and then $a$. This brings the state back to rail 0 up to a Pauli error.
\begin{center}
    \input{two-rail-correction}
\end{center}

We refer to $a$ and $b$ as \emph{switch bits}.
The circuit below shows the outward path. At step $i$, if the state leaves rail $r$ and enters rail $s$, the two measurement bits on its path are $z_{i,r}$ and $x_{i,s}$. In particular, at a crossed connection the two subscripts refer to different rails.
\begin{center}
    \input{outward-rail-circuit}
\end{center}

The Pauli error incurred from these teleportations depends on the path taken. For example, when $a=0$ and $b=1$ the state follows the path $0\to0\to1\to0\to0$. At the second switch it leaves rail 0 and enters rail 1, so we read $z_{2,0}$ and $x_{2,1}$. The outward $X$ error is therefore $X^{x_{1,0}\oplus x_{2,1}}$, and the state passes through the fixed $S^{-1}$ on rail 1.
\begin{center}
    \input{two-rail-example}
\end{center}
For general $a,b$, the outward teleportations take the state from rail 0 to rail $a$ and then to rail $a\oplus b$. So the first and second Pauli-$X$ errors incurred are determined by 
\begin{align}
    x_{1,a}=x_{1,0}\oplus a(x_{1,0}\oplus x_{1,1}) \qquad \text{and} \qquad x_{2, a\oplus b} = x_{2,0} \oplus (a \oplus b) (x_{2,0} \oplus x_{2, 1}).
\end{align}

Since the rail occupied at each step is indicated by a linear function of the switch bits, each selected measurement outcome has degree at most two. Thus the accumulated Pauli-$X$ error has degree at most two.

For the $Z$ error there is one additional contribution. Since $S^{-1}XS\propto XZ$, each outward $X$ error contributes an extra $Z$ precisely when $a\oplus b = 1$. The resulting $Z$ error therefore has degree at most three.

The same construction works for the parity of $k$ bits, each of which will control a switch on the outward and return path. 
The return path visits the same rails in reverse order. Every rail index is therefore linear in the switch bits, so the same degree bounds hold for any $k$. Once the switch bits are available, the chosen Bell measurements act on disjoint pairs of qubits and can all be performed in one round.

After this process, the Pauli error is  determined by a degree-3 $\FF_2$ polynomial of the measurement outcomes.
A Clifford circuit can turn this $Z$ error into an $X$ error. Thus, already at the next $T$ layer, we may need to remove an $S$ gate conditioned on a cubic polynomial of the measurement outcomes. We now generalize the construction to arbitrary bounded-degree polynomials, starting with a single monomial.

\paragraph{Conditioning on a product.}
Suppose the input is $S^{ab}\ket{\psi}$. Use three rails, numbered $0,1,2$, and start the data on rail 0 with an ancilla $\ket{0}$ on each other rail. The first switch exchanges rails 0 and 1 if $a=1$. The second exchanges rails 1 and 2 if $b=1$. If $a=0$, the data stays on rail 0 through both switches. If $a=1$, it reaches rail 1, and the second switch takes it to rail 2 exactly when $b=1$. We therefore put $S^{-1}$ on rail 2 and retrace the switches on fresh Bell pairs to return the data to rail 0.

For a product $a_1\cdots a_k$ of $k$ distinct switch bits, use rails $0,\ldots,k$. Switch $i$ exchanges rails $i-1$ and $i$ if $a_i=1$. The data reaches the fixed $S^{-1}$ on rail $k$ exactly when all $k$ bits are 1. 

We now give the general construction and bound both the degrees of the error polynomials and the number of ancillas. Because we will later implement the measurements coherently, we also track the phase, writing $\omega=e^{i\pi/4}$.

\begin{lemma}[Conditioning on a polynomial]
\label[lemma]{lem:polynomial-correction}
Let $f:\zo^\ell\to\zo$ be a multilinear polynomial over $\FF_2$ of degree at most $d$ with at most $M$ monomials, where $d,M\geq 1$. Given $m\in\zo^\ell$ and a single-qubit state $S^{f(m)}\ket{\psi}$, we can undo $S^{f(m)}$ up to a Pauli error using a teleportation network with $O(dM)$ ancilla qubits in total and one round of Bell measurements. Each measurement pairing depends on at most one bit of $m$.

The unmeasured outputs consist of one data qubit and $w\leq 2d+1$ helper qubits. Conditioned on a string $m'$ of measurement outcomes, their joint state is
\begin{align}
    \omega^{h'(m,m')} X^{f'(m,m')} Z^{g'(m,m')}\left(\ket{\psi}\ot\ket{0^w}\right), \notag
\end{align}
where $f'$ and $g'$ are multilinear polynomials over $\FF_2$ with $1+w$ coordinates, of degree at most $2d+1$ and $3d+1$, respectively, and $h'$ is a multilinear polynomial over $\ZZ_8$ of degree at most $6d+2$. Moreover, the data coordinates of $f'$ and $g'$ have $O(dM^2)$ and $O(dM^3)$ monomials, respectively.
\end{lemma}

\begin{proof}
If $f=0$, we simply teleport the data qubit once using a single Bell pair. 
\smallskip
\emph{Construction:} Otherwise, write $f=\mu_1\oplus\cdots\oplus\mu_s$ as a sum of $s\leq M$ monomials. Following the XOR construction of Speelman~\cite[Appendix~C]{speelman2016instantaneous}, we use two copies of the rails $0,\ldots,d$. The rails within each copy allow us to evaluate a monomial, while the copy containing the data keeps track of the running parity of the monomials evaluated so far.

We place the data on rail 0 of copy 0 and initialize the remaining $w=2d+1$ helper rails to $\ket{0}$.  After processing $\mu_i$, the data will be on rail 0 of copy $\mu_1\oplus\cdots\oplus\mu_i$.

Suppose, for example, that $\mu_i=ab$. In both copies we first exchange rails 0 and 1 if $a=1$, and then rails 1 and 2 if $b=1$. We then exchange the two copies at rail 2, regardless of $a$ and $b$. Finally, we undo the first two switches in reverse order.
\begin{center}
\begin{tikzpicture}[x=2.4cm,y=.86cm, font=\small,
    swap/.style={<->,>=stealth,semithick,shorten <=3pt,shorten >=3pt}]
    \foreach \p in {0,1}{
        \node[left] at (-.08,-\p) {copy $\p$};
        \foreach \j in {0,1,2}{\fill (\j,-\p) circle (1.6pt);}
        \draw[swap] (0,-\p) -- (1,-\p);
        \draw[swap] (1,-\p) -- (2,-\p);
    }
    \node[above] at (.5,0) {if $a=1$};
    \node[above] at (1.5,0) {if $b=1$};
    \draw[swap] (2,0) -- node[right] {fixed swap} (2,-1);
    \foreach \j in {0,1,2}{\node[below] at (\j,-1.08) {rail $\j$};}
\end{tikzpicture}
\end{center}
If the data starts on rail 0 of copy $p$, it reaches rail 2 exactly when $ab=1$. Thus it returns to rail 0 of copy $p\oplus ab$. For a product of $k$ bits we do the same thing, exchanging the copies at rail $k$. A constant term 1 simply exchanges the two copies at rail 0. Once we have processed all the monomials, we apply $S^{-1}$ to rail 0 of copy 1 and retrace the entire path using fresh Bell pairs. This removes $S^{f(m)}$ and returns the data to its starting rail up to a Pauli error.

At the end of the teleportation network, only the last qubit on each rail remains unmeasured. Thus, although the construction uses $O(dM)$ ancillary qubits, only $2d+1$ helper qubits remain at the output.

At each switch we teleport just the two rails involved, using two Bell pairs. The switch bit determines whether the pairing is straight or crossed. For a product of $k$ bits we use $k$ switches in each copy, one between the copies, and $k$ more in each copy to undo the first $k$. Including the return path, this uses at most $4(4k+1)$ Bell pairs. Summing over the monomials gives $O(dM)$ ancilla qubits. Since each switch uses fresh Bell pairs, once $m$ is given all the Bell measurements act on disjoint pairs of qubits and can be performed in parallel.

\smallskip
\emph{Bounding the Pauli errors:} Which of the $O(dM)$ measurement bits in $m'$ contribute to the Pauli error? As before, we take the $z$ bit on the rail the data leaves and the $x$ bit on the rail it enters. To tell whether a given bit lies on the path, we need to know both the copy and the rail within that copy.

The copy is given by the parity of the monomials whose fixed swaps we have passed on the outward path. Hence the indicator for either copy has degree at most $d$ and at most $M+1$ monomials. Within a copy, suppose we have gone through the first $t$ switches for $a_1\cdots a_k$. The data is on rail $t$ if all $t$ bits are 1, and on rail $j<t$ if the first zero occurs at $j+1$. The corresponding indicators are
$a_1\cdots a_t$ and $a_1\cdots a_j(1\oplus a_{j+1})
$,
respectively. Each has degree at most $d$ and at most two monomials. The same indicators apply in reverse order on the return path.

Multiplying the copy and rail indicators by the measurement bit gives a polynomial of degree at most $2d+1$ with $O(M)$ monomials. Taking the parity of the $O(dM)$ selected $x$ bits gives the claimed bounds for the data coordinate of $f'$. The same bounds hold for the parity of the selected $z$ bits.

There is one more contribution to the $Z$ error. Let $x_{\mr{out}}$ be the parity of the $x$ bits selected on the outward path. Only these $X$ errors pass through the middle gate, giving
\begin{align} \label{eq:xout-polynomial-updates}
    S^{-f(m)}X^{x_{\mr{out}}}S^{f(m)}
    =\omega^{-2f(m)x_{\mr{out}}}
    X^{x_{\mr{out}}}Z^{f(m)x_{\mr{out}}}.
\end{align}
The extra $Z$ exponent $f(m)x_{\mr{out}}$ has degree at most $d+(2d+1)=3d+1$ and $O(dM^3)$ monomials, as claimed.

The same degree bounds hold for the helper rails. Each monomial gadget restores every qubit to its original rail position and toggles its copy by a function of at most $d$ bits. Thus the copy is again a parity of degree-at-most-$d$ functions, and the position within the current gadget depends on at most $d$ bits. Only the helper starting on rail 0 of copy 1 can pass through the middle $S^{-1}$ gate. It does so when $f(m)=0$, so \Cref{eq:xout-polynomial-updates} applies with $1\oplus f(m)$ in place of $f(m)$ and with this helper's outward $X$ parity, since $S\ket{0}=\ket{0}$.

\emph{Bounding the phase:}
It remains to bound the degree of $h'$. Commuting through the middle gate contributes a phase exponent $-2p$, where $p$ has degree at most $3d+1$ over $\FF_2$. Putting the Paulis in order contributes terms of the form $4xz$, since $Z^zX^x=\omega^{4xz}X^xZ^z$. To bound these degrees over $\ZZ_8$, we use the identity
\begin{align}\label{eq:Ftwo-to-Zeight}
\bigoplus_i a_i
\equiv \sum_i a_i
-2\sum_{i<j}a_ia_j
+4\sum_{i<j<k}a_ia_ja_k
\pmod 8.
\end{align}
Applying this identity to the monomials of a degree-$r$ polynomial $q$ over $\FF_2$ shows that $q,2q,4q$ have degree at most $3r,2r,r$, respectively, over $\ZZ_8$. Thus $-2p$ has degree at most $2(3d+1)$, and so does $4xz$ since each of $x,z$ has degree at most $3d+1$ over $\FF_2$. Summing these contributions over all rails gives the desired bound of $6d+2$ on the degree of $h'$.
\end{proof}

After each $T$ gate we use the gadget of \Cref{lem:polynomial-correction}, with $f$ the incoming $X$ exponent. In the first layer $f=0$, so the gadget is just ordinary teleportation. Each gadget supplies the input wire for the next layer. Qubits on which no $T$ gate acts stay on their current wires. We call the Bell measurements for layer $k$ \emph{round $k$} and write $m_k$ for their outcomes.

\begin{claim}\label{claim:polynomial-degree-from-depth}
    After $D\geq 1$ layers of $T$ gates, the error on the data and all helper rails, conditioned on the measurement outcomes $m=(m_1,\ldots,m_D)$, is
    \begin{align}
        \omega^{h_D(m)} X^{f_D(m)} Z^{g_D(m)}.
    \end{align}
    The polynomials $f_D,g_D$ over $\FF_2$ have degree at most $(3^D-1)/2$, and $h_D$ over $\ZZ_8$ has degree at most $3^D-1$.
\end{claim}
\begin{proof}
    Let $d_j$ bound the degree of the Pauli exponents after round $j$, and let $M_j$ count the distinct monomials appearing in the exponents on the $n$ data qubits, taking $M_j=1$ if there are none. Each ordinary teleportation in round 1 contributes one linear term to each of the $X$ and $Z$ exponents of the teleported qubit. Thus we can take $d_1=1$ and $M_1\leq 2n$.

    A Clifford circuit takes linear combinations of the Pauli exponents over $\FF_2$, so it cannot increase their degree or introduce new monomials. For each $T$ gate in layer $j+1$, the incoming $X$ exponent determines the $S$ correction. Applying \Cref{lem:polynomial-correction} to at most $n$ such gates and adding the new Pauli exponents to the old ones, we may take
    \begin{align}
        d_{j+1}=3d_j+1, \qquad M_{j+1}\leq c n d_j M_j^3 \qquad (1\leq j<D)
        \label{eq:pauli-size-recurrence}
    \end{align}
    for an absolute constant $c$. The helper rails do not participate in subsequent layers, so only the data coordinates enter the recurrence for $M_j$. Solving the first recurrence gives $d_D=(3^D-1)/2$.

    The first round introduces no phase. For $j\geq 2$, the gadgets in round $j$ contribute phase terms of degree at most $6d_{j-1}+2=2d_j$ by \Cref{lem:polynomial-correction}. For the Clifford generators we have
    \begin{align}
        HX^xZ^zH=\omega^{4xz}X^zZ^x,\qquad
        SX^xZ^zS^\dagger=\omega^{2x}X^xZ^{x\oplus z}.
    \end{align}
    Conjugating by a $\CNOT$ introduces no additional phase. When $x,z$ have degree at most $d_j$ over $\FF_2$, both $4xz$ and $2x$ have degree at most $2d_j$ over $\ZZ_8$ by \Cref{eq:Ftwo-to-Zeight}.

    For a $T$ gate in layer $j\geq 2$ we have
    \begin{align}
        TX^x=\omega^{-x}S^xX^xT.
    \end{align}
    Here $x$ has degree at most $d_{j-1}$ over $\FF_2$, so $-x$ has degree at most $3d_{j-1}<d_j$ over $\ZZ_8$. Finally, when combining a new Pauli error with an existing one, commuting the new $Z^z$ past the existing $X^x$ contributes another term $4xz$. All contributions to $h_D$ therefore have degree at most $2d_D=3^D-1$.
\end{proof}

The Pauli exponents can involve many measurement outcomes. We next exploit the fact that each individual switch depends on at most one of them.

\subsection{From adaptive Bell measurements to Toffoli gates}
\label{sec:bell-switches}

Consider the circuit $T C_3 T C_2 T C_1$ on one qubit. The first gadget teleports $T C_1\ket{\psi}$ directly into $C_2$. The second gadget both corrects the possible $S$ error and teleports the data into $C_3$. For each adaptive gadget we show only the last Bell pair on its return path.

\begin{center}
    \input{teleportation-rounds}
\end{center}

Each pairing in round $k$ depends on at most one bit of $m_1,\ldots,m_{k-1}$. Thus all the Bell measurements in a round can be performed in parallel.
We call a qubit measured in round $k$ a \emph{round-$k$ qubit}. We retain this terminology when we defer all measurements to the end of the circuit.

A single outcome may control many switches. If we fan it out after each round of Bell measurements, we still alternate between Clifford and constant-depth quantum circuits for each $T$ layer. We would like to perform all the fanout at the beginning of the circuit. The difficulty is that the measurement outcomes we wish to fan out are only available after the change of basis for the Bell measurements. We first show how to push all of these Hadamards to the end of the circuit, leaving a sequence of Toffoli gates. In the next subsection, we show how to encode the qubits beforehand so that each round of Toffoli gates can be performed in parallel, without having to decode and re-encode between rounds.

Recall that $(H_u\ot I)\CNOT_{u\to v}=(H_u\ot H_v)\CZ_{u,v}(I\ot H_v)$. In this form the Bell measurement ends with a Hadamard on each wire. 

Consider a switch controlled by an earlier outcome $s$. When $s=0$, we pair $u_0$ with $v_0$ and $u_1$ with $v_1$. When $s=1$, we cross the pairings. On computational basis states $u_0, u_1, v_0, v_1$, the resulting phase is
\begin{align}
    (-1)^{(1-s)(u_0v_0+u_1v_1)+s(u_0v_1+u_1v_0)}
    = (-1)^{u_0v_0+u_1v_1}\cdot(-1)^{s(u_0+u_1)(v_0+v_1)}.
\end{align}
The first factor gives the two straight connections $\CZ_{u_0,v_0}$ and $\CZ_{u_1,v_1}$. The second gives one $\CCZ$ on $(s,u_i,v_j)$ for each $i,j\in\zo$.

The circuit on the left includes the last Hadamard on the wire $s$ from the earlier Bell measurement. Moving this Hadamard to the end turns each $\CCZ$ into a Toffoli with \emph{target} $s$.
\begin{center}
    \input{bell-switch-hadamard}
\end{center}
Indeed, $HZH=X$ gives
\[
    \CZ_{s,u} H_s = H_s \CNOT_{u\to s},
    \qquad
    \CCZ_{s,u,v} H_s = H_s \CCX_{u,v\to s}.
\]
The two fixed $\CZ$ gates act only on the $u$ and $v$ wires, and are independent of previous measurement outcomes.

The same argument applies when $s$ controls many switches across several subsequent rounds. Applying this transformation to every measurement qubit gives the following structure for the entire adaptive teleportation circuit.

\begin{claim}\label{claim:coherent-adaptive-teleportation-decomp}
    The $D$ rounds of Bell measurements can be implemented coherently by a circuit of the form
    \begin{align}
        \underbrace{C}_{\text{Clifford}}
        \quad
        \underbrace{G_2\quad\cdots\quad G_D}_{\text{Toffoli gates}}
        \quad
        \underbrace{H}_{\text{Hadamard layer}}.
    \end{align}
    Round 1 requires no Toffoli gates. For $2\leq k\leq D$, each gate in $G_k$ has two round-$k$ qubits as controls and a round-$\ell$ qubit as target for some $1\leq\ell<k$.
\end{claim}
\begin{proof}
    The initial Hadamards and fixed $\CZ$ gates of each round act only on qubits that have not participated in any previous round of Bell measurements. Thus we can move these gates to the beginning of the circuit and absorb them into a single Clifford circuit.

    We now move the final Hadamard on each measurement qubit through all subsequent gates, as described above. Each $\CCZ$ gate in round $k$ acts on two round-$k$ qubits and one round-$\ell$ qubit for some $\ell<k$. Consequently, it becomes a Toffoli gate with the two round-$k$ qubits as controls and the round-$\ell$ qubit as target. This transformation preserves the ordering of the rounds, giving the desired circuit.
\end{proof}

In particular, any use of a qubit as a control precedes every use of that qubit as a target. A single qubit may still participate in many Toffoli gates within one $G_k$. We next show how to encode the qubits so that all the gates in each $G_k$ can be applied in parallel.

\subsection{Parallelizing Toffoli gates with the quantum parity code}

\paragraph{Grid encoding.}
We would like to encode each qubit in a way that allows it to serve as a control or as a target for many Toffoli gates in parallel. We accomplish this by combining two simple encodings. Encoding a bit as the parity of several bits allows us to target it many times in parallel, whereas making copies of a bit allows us to use it as a control many times in parallel.

Combining these two ideas, we encode a qubit $a$ into an $R\times C$ grid of qubits as follows.
\begin{align}
\ket{a}_{R,C}
\propto
\sum_{a_1\oplus\cdots\oplus a_R=a}
\overbrace{
\left|
\begin{matrix}
a_1 & a_1 & \cdots & a_1 \\
a_2 & a_2 & \cdots & a_2 \\
\vdots & \vdots & \ddots & \vdots \\
a_R & a_R & \cdots & a_R
\end{matrix}
\right\rangle
}^{C\text{ columns}}.
\end{align}

This grid encoding is simply a Clifford computation. We prepare the first column by initializing $R-1$ ancillas in $\ket{+}$ and computing their parity into the qubit holding $\ket{a}$. We then fan out each qubit in the first column to the remaining $C-1$ columns.

This encoding is known in the quantum error correction literature as the \emph{quantum parity code}~\cite{ewert2016ultrafast}. An important feature of this encoding is that the logical $X$ and $Z$ operators have many disjoint representatives. In particular, for any row $i$ and column $j$, we can write the logical $X$ and $Z$ operations as
\begin{align}
    \overline{X} = \prod_{k=1}^{C} X_{i,k}, \qquad
    \overline{Z} = \prod_{k=1}^{R} Z_{k,j}.
\end{align}
Indeed, flipping an entire row changes the parity of the encoded bit, whereas applying $Z$ to an entire column introduces a phase determined by this parity.

Now how can we use this to implement $\CCX$ gates? Let $a, b, t$ be the encoded values of the qubits, so we would like to implement $\ket{a, b, t} \to \ket{a, b, t \oplus ab}$. We can decompose $ab$ as 
\begin{align}
    ab = \pbra{\bigoplus_{i=1}^{R_a} a_i} \pbra{\bigoplus_{j=1}^{R_b} b_j} = \bigoplus_{i, j} a_i b_j.
\end{align}
Let $(R_a, C_a), (R_b, C_b), (R_t, C_t)$ be the dimensions for the grid encodings of $a, b, t$. Suppose first that $C_t=1$. For each pair $(i,j)$ we apply a $\CCX$ gate with controls $a_i,b_j$ and a distinct target qubit in the column encoding $t$. This requires $R_t\geq R_aR_b$. Since each $a_i$ is used $R_b$ times and each $b_j$ is used $R_a$ times, we can apply all these gates in parallel if $C_a\geq R_b$ and $C_b\geq R_a$.

For example, let $R_a=R_b=C_a=C_b=2$ and $R_t=4$. Each color below identifies the two controls and the target of one $\CCX$ gate.
\begin{center}
    \input{grid-ccx}
\end{center}
For the term $a_i b_j$ we use entry $(i,j)$ of the matrix for $a$ and entry $(j,i)$ of the matrix for $b$. Thus each physical qubit is used exactly once, and the parity of the target column changes from $t$ to $t\oplus ab$.

For $C_t>1$, we assign each product $a_i b_j$ to a distinct row of the target and repeat the same operation in every column of that row. This requires $C_a\geq C_t R_b$ and $C_b\geq C_t R_a$. For any fixed choice of the control row bits, each product equal to 1 flips an entire row, hence applies a logical $X$. The net operation on the target is therefore $\overline{X}^{ab}$, independent of the particular row bits encoding $a$ and $b$. By linearity this implements a logical $\CCX$ on arbitrary superpositions of codewords.

\begin{claim}\label{claim:grid-parallelizes-CCX}
    There is a choice of grid dimensions for each of the measurement qubits such that, once encoded, each $G_k$ can be implemented in a single layer of disjoint $\CCX$ gates. Moreover, each grid contains at most $B^{2^{D-1}-1}$ qubits, where $B\geq 1$ bounds the number of Toffoli gates in any $G_k$.
\end{claim}

\begin{proof}
    We fix an $R_k\times C_k$ grid for each round-$k$ qubit. In $G_k$ both controls have $R_k$ rows, and the target belongs to some round $\ell<k$. For a single $\CCX$ gate the construction above requires $R_\ell\geq R_k^2$ and $C_k\geq R_k C_\ell$. To implement up to $B$ such gates in parallel, we allocate disjoint rows for each use of a target and disjoint columns for each use of a control. Thus it suffices that
    \begin{align}
        R_\ell \geq B R_k^2 \qquad \text{and} \qquad C_k \geq B R_k C_\ell. \label{eq:grid-encoding-dimension-requirements}
    \end{align}
    We can satisfy both inequalities simultaneously by choosing all grids to contain the same number of qubits. Indeed, if $R_kC_k=R_\ell C_\ell$, then the two inequalities are equivalent.
    For the $D$ measurement rounds, set
    \begin{align}
        R_D = 1, \qquad R_{k-1} = BR_k^2 \quad (2\leq k\leq D), \qquad C_k = \frac{R_1}{R_k} \quad (1\leq k\leq D).
    \end{align}
    For any $\ell<k$, we then have that $R_\ell\geq R_{k-1}=BR_k^2$, and consequently $\frac{C_k}{C_\ell}
    =\frac{R_\ell}{R_k}
    \geq BR_k$, as required in \Cref{eq:grid-encoding-dimension-requirements}. Every grid contains $R_kC_k=R_1=B^{2^{D-1}-1}$ qubits. As $k$ increases, the grids have fewer rows and more columns.
\end{proof}

\begin{lemma}[Coherent Bell measurements]\label{lem:adaptive-bell-cqc}
    The Bell measurements of \Cref{claim:coherent-adaptive-teleportation-decomp} can be implemented coherently in $\mathsf{CQC}$, where the $\mathsf{Q}$ block consists of at most $D-1$ layers of disjoint Toffoli gates. For $N$ measured qubits, the encoding uses at most $N(R_1-1)$ additional ancillas, where $R_1=B^{2^{D-1}-1}$ and $B$ is as in \Cref{claim:grid-parallelizes-CCX}.
\end{lemma}
\begin{proof}
    After the initial Clifford circuit of \Cref{claim:coherent-adaptive-teleportation-decomp}, we encode all $N$ qubits at once using the grids of \Cref{claim:grid-parallelizes-CCX}. This is a Clifford computation and uses $R_1-1$ ancillas per qubit. We then apply $G_2,\ldots,G_D$ in order, each in one layer of disjoint Toffoli gates. Each layer has constant two-qubit depth. Finally we decode, returning the encoding ancillas to $\ket{0}$, and apply the final Hadamards. Both operations are Clifford.
\end{proof}

\subsection{Correcting the remaining Pauli errors}

At this point, on input $\ket{\psi}$, the coherent teleportation circuit produces the state
\begin{align}\label{eq:state-before-pauli-corrections}
    \frac{1}{\sqrt{2^N}}\sum_{m\in\zo^N} \omega^{h(m)} \ket{m} \ot X^{f(m)} Z^{g(m)}\left(U\ket{\psi}\ot\ket{0^w}\right),
\end{align} 
where $N$ is the number of measurement bits and $w$ is the number of helper rails. To see that the amplitudes have equal magnitude, consider the teleportations in their original order. Conditioned on all earlier outcomes, each teleportation uses a fresh Bell pair and has four equally likely outcomes, even when the input is entangled with other qubits. By \Cref{claim:polynomial-degree-from-depth}, the coordinates of $f,g:\zo^N\to\zo^{n+w}$ have degree at most $\Delta\coloneqq(3^D-1)/2$ over $\FF_2$, and $h$ has degree at most $2\Delta$ over $\ZZ_8$.

We could compute each $f_i(m)$ by evaluating its monomials in parallel and then taking their parity. The quantum parity code lets us avoid this last step. We apply one logical $X$ for each monomial that evaluates to 1, using a different row for each monomial. We do the same for $g_i(m)$ using logical $Z$ operators on columns.

\begin{lemma}[Polynomial-controlled Pauli corrections]\label{lem:pauli-corrections-CQC}
    Let $\Delta\geq 1$. Let $f,g:\zo^N\to\zo^n$ be polynomials over $\FF_2$ of degree at most $\Delta$, and let $h:\zo^N\to\ZZ_8$ be a polynomial of degree at most $2\Delta$. Then the transformation
\begin{align}
    \ket{m}\ket{\psi}
    \longmapsto
    \omega^{-h(m)}\ket{m}Z^{g(m)}X^{f(m)}\ket{\psi}
\end{align}
can be implemented exactly in $\mathsf{CQC}$, where the $\mathsf{Q}$ block has depth $O(\log(\Delta+1))$. The circuit uses at most $nN^{O(\Delta)}$ additional ancillas, all of which are returned to $\ket{0}$.
\end{lemma}

\begin{proof}
    For $N\leq 1$, the Pauli corrections are Clifford since $f$ and $g$ are affine. For $N=1$, a single diagonal gate on the measurement qubit supplies the phase. For $N=0$, we absorb the global phase into a single-qubit gate. Neither case requires ancillas, so we may assume $N\geq 2$.

    For each output qubit $i$, let $M_f$ and $M_g$ be the numbers of monomials in $f_i$ and $g_i$, respectively. We encode this qubit in a grid with $\max\{1,M_f\}$ rows and $\max\{1,M_g\}$ columns. We also fan out each bit of $m$ so that every physical gate below has its own copies of the controls. Both steps are Clifford computations.

    For each monomial of $f_i$, we flip every qubit in its assigned row conditioned on that monomial. The rows are disjoint, so all these operations can be done in parallel. Their product is the logical $X^{f_i(m)}$. For each monomial of $g_i$, we then apply $Z$ to every qubit in its assigned column conditioned on that monomial, giving the logical $Z^{g_i(m)}$. For each physical gate we compute the product of its control bits using a balanced tree of Toffoli gates, apply the controlled gate, and reverse the tree. Each of the two steps takes depth $O(\log(\Delta+1))$.

    We can correct the phase in parallel with these operations. Let $m[i]$ denote the $i$th bit of $m$. Writing $h(m)=\sum_S\alpha_S\prod_{i\in S}m[i]$ over $\ZZ_8$, we have
    \begin{align}
        \omega^{-h(m)}=\prod_S \omega^{-\alpha_S\prod_{i\in S}m[i]}.
    \end{align}
    For each $S$, we compute the product into a fresh ancilla, apply $T^{-\alpha_S}$, and uncompute. The empty product is 1. Since $|S|\leq 2\Delta$, this also takes depth $O(\log(\Delta+1))$.

    Finally we decode the grids and undo the fanout in a single Clifford circuit. A multilinear polynomial of degree at most $r$ in $N$ bits has at most $(N+1)^r$ monomials. Thus each grid has at most $(N+1)^{2\Delta}$ cells, and $h$ has at most this many monomials. Each cell and each phase term uses $O(\Delta)$ copies and work qubits, giving the claimed bound.
\end{proof}

Applying \Cref{lem:pauli-corrections-CQC} to all $n+w$ output qubits in \Cref{eq:state-before-pauli-corrections} gives
\begin{align}
    \ket{+}^{\ot N} \ot U \ket{\psi} \ot \ket{0^w}.
\end{align}
Hadamards on the first register return the measurement qubits to $\ket{0}$.

\subsection{Putting everything together}

By \Cref{lem:adaptive-bell-cqc,lem:pauli-corrections-CQC}, our circuit so far has the form
\begin{align}
    \underbrace{\mathsf{CQ}}_{\text{resource preparation}}
    \quad
    \underbrace{\mathsf{CQC}}_{\text{adaptive teleportation}}
    \quad
    \underbrace{\mathsf{CQC}}_{\text{final corrections}}.
\end{align}
This gives $\mathsf{CQCQCQC}$. To obtain $\mathsf{CQCQC}$, we will absorb the $T$ gates from resource preparation into the $\mathsf{Q}$ circuit for adaptive teleportation.

Recall the right-hand circuit for a switch in \Cref{sec:bell-switches}. Consider the first switch of an $S^{-1}$ correction gadget, and let $u_0$ be the incoming qubit on which we applied $T$ during resource preparation. Since $T_{u_0}$ commutes with the initial Hadamards on $v_0$ and $v_1$ and with both $\CZ$ gates, we can move it past the Clifford gates shown in blue.
\begin{center}
    \input{bell-switch-t}
\end{center}
This would allow us to apply the entire $T$ layer immediately before the Toffoli gates. However, at this point in the circuit we have already encoded the measurement qubits into the parity encoding. We therefore need to implement a logical $T$ gate in constant depth. 

\begin{lemma}[Logical $T$ gates]\label{lem:logical-t}
    A logical $T$ gate on an $R\times C$ quantum parity code can be implemented in constant depth provided that $C\geq R^2$.
\end{lemma}
\begin{proof}
    Consider a term in $\ket{a}_{R,C}$ with row bits $a_1,\ldots,a_R$. Since their parity is $a$, \Cref{eq:Ftwo-to-Zeight} gives
    \begin{align}
        \omega^a
        = \prod_i \omega^{a_i}
          \prod_{i<j} \omega^{-2a_i a_j}
          \prod_{i<j<k} \omega^{4a_i a_j a_k}.
    \end{align}
    The three products are implemented by $T$, controlled-$S^{-1}$, and $\CCZ$ gates, respectively. Each $a_i$ appears in $1+(R-1)+\binom{R-1}{2}\leq R^2$ gates. Using a different qubit in row $i$ for each occurrence makes all the gates disjoint, so they can be applied in constant depth. Every term in the codeword acquires the same phase $\omega^a$, as desired.
\end{proof}

We can now formally prove the main lemma of this section.
\constantTDepthLemma*
\begin{proof}
    We may assume $n\geq 2$ and $D\geq 1$, since otherwise the result is immediate. Since $T^\dagger=TS^{-1}$, we may absorb each additional $S^{-1}$ into the preceding Clifford layer without increasing the $T$-depth. A trailing Clifford circuit can be absorbed into the last Clifford circuit of the simulation. We prepare the Bell pairs and helper qubits for all the gadgets and apply the fixed $S^{-1}$ gates. We then apply the Clifford layers of $U$ in their original order, starting on the input wires. Whenever a wire encounters a $T$ gate, we use the output wire of its gadget for the next Clifford layer. Since the gadget returns the data to a fixed rail, we know this wire in advance. No subsequent Clifford layer touches the wire carrying that $T$ gate, so we can move all the $T$ gates past the remaining Clifford layers. By the commutation above, we can also perform the initial Clifford gates of the Bell measurements before applying any $T$ gates.

    We now encode the measurement qubits as in \Cref{lem:adaptive-bell-cqc}, with one modification. We multiply \emph{every} column count $C_k$ by $R_1^2$. This preserves the ratios $C_k/C_\ell$ and hence both inequalities in \Cref{eq:grid-encoding-dimension-requirements}. Since $R_k\leq R_1$, every grid now has at least $R_k^2$ columns. This completes the first Clifford circuit.

    By \Cref{lem:logical-t}, we can apply all the logical $T$ gates in constant depth. We then apply at most $D-1$ layers of Toffoli gates as in \Cref{lem:adaptive-bell-cqc}. Together these form the first $\mathsf{Q}$ circuit, of depth $O(D)$.

    Decoding and applying the final Hadamards of the Bell measurements gives \Cref{eq:state-before-pauli-corrections}. We combine these Clifford operations with the initial Clifford circuit of \Cref{lem:pauli-corrections-CQC}. By \Cref{claim:polynomial-degree-from-depth}, we can take $\Delta=(3^D-1)/2$, so the second $\mathsf{Q}$ circuit has depth $O(\log(\Delta+1))=O(D)$. The last Clifford circuit finishes the corrections, resets the measurement register with Hadamards, and swaps the output back to the input wires if necessary. This implements $U$ exactly and returns all additional ancillas to $\ket{0}$.

    \paragraph{Ancilla complexity.}
    Recall that $n$ is the width of the original circuit, including its ancillas, and $D$ is its $T$-depth. We count only the additional qubits used by the simulation.

    \emph{Teleportation network.}
    Before encoding, the network consists of $n$ data outputs, $w$ helper outputs, and $N$ qubits on which we perform Bell measurements. Since we start with $n$ qubits, the network uses $N+w$ ancillas. We first bound this quantity.

    Each $T$ gate in the first layer uses one Bell pair, so the first round uses at most $2n$ ancillas. For the remaining rounds, recall that $d_j=(3^j-1)/2$ bounds the degree of the Pauli exponents after round $j$, and $M_j$ counts the distinct monomials in these exponents across the $n$ data qubits. The intervening Clifford layer increases neither quantity. By \Cref{lem:polynomial-correction}, each of the at most $n$ gates in layer $j+1$ requires $O(d_j M_j)$ ancillas. These include the Bell pair whose output feeds the next layer. Thus
    \begin{align}
        N+w \leq 2n + \sum_{j=1}^{D-1} O(nd_j M_j).
    \end{align}

    The first round gives $M_1\leq 2n$, and \Cref{eq:pauli-size-recurrence} gives $M_{j+1}\leq c n d_j M_j^3$ for an absolute constant $c$. Taking logarithms and iterating gives
    \begin{align}
        \log M_j
        &\leq 3^{j-1}\left(\log M_1+\sum_{i=1}^{j-1}\frac{\log(c n d_i)}{3^i}\right)
        = O\bigl(3^{j-1}\log n\bigr),
    \end{align}
    since $d_i=O(3^i)$ and $\sum_{i\geq 1}(i+1)/3^i$ converges. Substituting into the ancilla count above gives $N+w\leq n^{O(3^D)}$.

    \emph{Encoding the measurement qubits.}
    Each controlled switch contributes four Toffoli gates and performs Bell measurements on four fresh qubits. We may therefore take $B=N+1$ as an upper bound on the number of Toffoli gates in any one round before encoding. The grids in \Cref{claim:grid-parallelizes-CCX} each contain $R_1=B^{2^{D-1}-1}$ qubits. To implement the logical $T$ gates, we multiplied the number of columns by $R_1^2$, so the $N$ grids together contain
    \begin{align}
        N R_1^3 = N (N+1)^{3(2^{D-1}-1)} \leq n^{O(6^D)}
    \end{align}
    qubits.

    \emph{Final corrections.}
    We correct the Pauli errors on all $n+w$ output qubits and the relative phases of the $N$-bit measurement register. By \Cref{claim:polynomial-degree-from-depth}, the Pauli exponents have degree at most $\Delta=(3^D-1)/2$ and the phase exponent has degree at most $2\Delta$. Thus \Cref{lem:pauli-corrections-CQC} uses at most
    \begin{align}
        (n+w)N^{O(\Delta)} \leq n^{O(9^D)}
    \end{align}
    additional ancillas.

    Summing the three bounds gives at most $n^{2^{O(D)}}$ additional ancillas. For constant $D$, this is polynomial in $n$ and both $\mathsf{Q}$ circuits have constant depth, proving $\mathsf{K} \subseteq \mathsf{CQCQC}$.
\end{proof}

We can say a little more about the simulation we have just constructed.
Although the depths of the two $\mathsf{Q}$ blocks depend on $D$, we can replace each of them by just two layers of single-qubit diagonal gates interleaved with Clifford circuits.
This observation allows us to prove the following lemma from the introduction.

\elevenDiagonalLayersLemma*

\begin{proof}
By \Cref{lem:MH-in-qkqkq}, it suffices to show that any circuit in $\mathsf{K}$ can be implemented using four layers of single-qubit diagonal gates interleaved with Clifford circuits.
Indeed, replacing both $\mathsf{K}$ blocks in the exact simulation by such circuits gives $3+2\cdot 4=11$ diagonal layers in total.

Consider the two $\mathsf{Q}$ blocks in the proof of \Cref{lem:k-in-cqcqc}.
The key observation is that both consist entirely of classical reversible gates and diagonal gates, each acting on at most three qubits.
On computational basis states, each such block therefore acts as
\[
    \ket{x} \longmapsto e^{i\theta(x)}\ket{f(x)},
\]
where $f$ is a permutation.
The idea is to use one diagonal layer to compute $f(x)$ and apply the phase, and a second to erase $x$.

Since the block has constant depth, each bit of $f(x)$ depends on only constantly many bits of $x$.
Running the circuit backwards gives the same conclusion for $f^{-1}$.
Likewise, we can write $\theta(x)$ as a sum of functions of constantly many bits of $x$, one for each diagonal gate in the block.

We first show how to implement
\[
    \ket{x}\ket{y} \longmapsto e^{i\theta(x)}\ket{x}\ket{y\oplus f(x)}
\]
using a single layer of single-qubit diagonal gates surrounded by Clifford circuits.
Conjugating this operation by Hadamards on the second register gives the diagonal unitary
\[
    \ket{x}\ket{y} \longmapsto
    e^{i\left(\theta(x)+\pi\sum_j y_j f_j(x)\right)}\ket{x}\ket{y}.
\]
Writing $z=(x,y)$ and expanding each summand in the Fourier basis, we obtain
\[
    \theta(x)+\pi\sum_j y_j f_j(x)
    = \sum_S \alpha_S (-1)^{\bigoplus_{i\in S} z_i}
\]
for some $\alpha_S \in \R$.
Since each contribution to $\theta(x)$ and each $y_j f_j(x)$ depends on only constantly many bits, there are only polynomially many nonzero Fourier coefficients.

We can now implement all of these phases in parallel.
For each $S$ with $\alpha_S \neq 0$, we compute the parity $\bigoplus_{i\in S} z_i$ into a fresh ancilla using $\CNOT$ gates.
We then apply the rotations $e^{i\alpha_S Z}$ to the corresponding ancillas in parallel and uncompute the parities.

Taking $y=0$, we have thus implemented $\ket{x}\ket{0} \mapsto e^{i\theta(x)}\ket{x}\ket{f(x)}.$
We swap the two registers and repeat the construction with $f^{-1}$ in place of $f$ and $\theta=0$, giving $e^{i\theta(x)}\ket{f(x)}\ket{x}\mapsto e^{i\theta(x)}\ket{f(x)}\ket{0}$.
This implements the desired block exactly using two layers of single-qubit diagonal gates and polynomially many clean ancillas.
\end{proof}

\subsection{Geometric locality of the collapse}\label{sec:geometric-locality}

\begin{proposition}[One-dimensional locality]\label{prop:local-mh}
    The collapse in \Cref{thm:mh-collapse} holds even when every two-qubit gate in the simulation acts on nearest neighbors on a line. The same ancilla bounds hold, and $14$ alternations suffice for the exact simulation and $6$ for the approximate simulation. If the original circuit has total $\mathsf{Q}$-depth $d$, the simulations have total $\mathsf{Q}$-depth $2^{O(d)}$.
\end{proposition}

\begin{proof}
    Since Clifford circuits have unrestricted depth, we are free to rearrange the qubits between consecutive $\mathsf{Q}$ blocks. It therefore suffices to make each $\mathsf{Q}$ block geometrically local separately.
    We only need to consider the two $\mathsf{Q}$ blocks in the simulation of a circuit of $T$-depth $D$ in \Cref{lem:k-in-cqcqc} since the other $\mathsf{Q}$ blocks consist of single-qubit gates. 

    For each block, join two qubits if they participate in a common gate. We show that each connected component has size $2^{O(D)}$. We can then place each component on a consecutive interval of the line and perform the necessary swaps in parallel across intervals.

    \emph{First block.}
    The disjoint gates implementing the logical $T$ layer give components of size at most three. Each subsequent Toffoli gate has two fresh controls. Indeed, the controls in round $k$ belong to round-$k$ grids, which no earlier Toffoli gate touches, and we reserve separate columns for the logical $T$ gates.\footnote{For $k\geq 2$, a round-$k$ grid has $C_k=(N+1)R_k C_{k-1}$ columns. At most $N$ logical Toffoli gates use this grid as a control, each requiring at most $R_k C_{k-1}$ columns. This leaves at least $R_k C_{k-1}\geq R_k^2$ columns for \Cref{lem:logical-t}. Round~1 grids never serve as controls.}
    Thus each Toffoli gate attaches two new qubits to the component containing its target. Since the gates in each layer are disjoint, a component can at most triple in size per layer. After at most $D-1$ layers, each component has size at most $3^D$.

    \emph{Second block.}
    In \Cref{lem:pauli-corrections-CQC}, each grid cell receives at most one controlled $X$ and one controlled $Z$, each with its own copies of the controls and its own workspace. The phase corrections also use separate qubits. Thus each component has size $O(\Delta+1)=2^{O(D)}$.

    Both blocks have depth $O(D+1)$ before routing. Even bringing each pair together and back one gate at a time within each interval gives depth $2^{O(D)}$. Since $D=O(d+1)$, the claimed bound follows.
\end{proof}

For adaptive circuits, we use a second spatial dimension to implement the Clifford blocks in constant quantum depth.

\begin{corollary}[Two-dimensional locality]\label{cor:local-adaptive-rounds}
    Both simulations in \Cref{cor:adaptive-rounds} can be implemented in constant quantum depth on a two-dimensional square lattice with nearest-neighbor gates and global parity feedforward, using at most eight measurement rounds in the exact case and three in the approximate case. We use polynomially many ancillas and choose the input and output locations along opposite edges of the lattice.
\end{corollary}

\begin{proof}
    Raussendorf, Browne, and Briegel showed that a single round of measurements on a two-dimensional cluster state suffices to implement any Clifford circuit~\cite{raussendorf2002oneway,raussendorf2003measurement}. For an explicit construction using Bell measurements and $O(r^2)$ ancillas for $r$ qubits, see~\cite[Lemma~A.2 and Fig.~3]{foxman2025random}.

    Implement each Clifford block of \Cref{prop:local-mh} on a strip of the square lattice with inputs on the left and outputs on the right. Correct the output Paulis using parities of the measurement outcomes. Placing the strips side by side, we can apply each intervening $\mathsf{Q}$ block directly along their common edge. As in \Cref{cor:adaptive-rounds}, only the Clifford blocks require measurements.
\end{proof}

\section{Proof of \autoref{lem:MH-in-qkqkq}: reducing to Clifford+\texorpdfstring{$T$}{T} circuits}

We begin by showing that $\MH \subseteq_\eps \mathsf{CQKQC}$.
This simpler approximate simulation illustrates the main ideas behind \cref{lem:MH-in-qkqkq}.
We then improve upon it in two ways.
First, we show how to make the simulation exact using a single round of amplitude amplification, giving $\MH \subseteq \mathsf{CQKQKQC}$.
The key technical ingredient is a way to implement the reflection about the all-zero state in constant $T$-depth.
Second, we use the Solovay--Kitaev theorem to eliminate the two outer Clifford circuits from our approximate simulation, giving $\MH \subseteq_\eps \mathsf{QKQ}$.
This also reduces the number of ancillas from $\poly(n, 1/\eps)$ to $\poly(n, \log(1/\eps))$.
In particular, with polynomially many ancillas, we can achieve exponentially small error $\eps = 2^{-\poly(n)}$, whereas our first simulation only achieves inverse-polynomial error.

\subsection{Approximate simulation of \texorpdfstring{$\MH$}{MH}}

We first show that any unitary in $\MH$ can be written, up to a global phase, as a constant number of alternations between Clifford circuits and parallel layers of single-qubit rotations $e^{i\theta Z}$.
Since the Clifford circuits do not contribute to the $T$-depth, our task is to approximately implement these rotations in constant $T$-depth.
The main idea is to use \emph{phase kickback}.
To see how this works, recall that, up to a global phase, $e^{i\theta Z}$ is simply the gate $\diag(1, e^{-2i\theta})$.
Suppose we had an eigenstate of a cyclic shift operator that has an eigenvalue close to $e^{-2i\theta}$.
Then, by applying the cyclic shift controlled on the data qubit, we could kick this phase back onto the data qubit while leaving the eigenstate unchanged, thereby approximating the desired rotation.

We will show that such a controlled cyclic shift can be implemented in $T$-depth $2$, regardless of the number of qubits being permuted.
Thus, given the appropriate ancilla states, we can approximately implement an entire layer of single-qubit rotations in $T$-depth $2$.
We will also show how to prepare all of these ancilla states in parallel in $\mathsf{CQC}$.
Since phase kickback leaves them unchanged, we can prepare them at the beginning of the computation and uncompute them at the end.
This gives
\[
    \MH \subseteq_\eps \mathsf{CQCKCQC} = \mathsf{CQKQC},
\]
where the equality follows from the fact that we can absorb the two inner Clifford circuits into the constant-$T$-depth circuit without increasing its $T$-depth.

\begin{lemma}
\label{lem:reduction-to-z-rotations}
For every $U \in \MH$, there exists $\gamma \in \R$ such that $U = e^{i\gamma} U_0$, where $U_0$ consists of $O(1)$ alternating blocks of polynomial-size Clifford circuits and parallel layers of single-qubit rotations $e^{i\theta Z}$, containing $\poly(n)$ rotations in total.
\end{lemma}

\begin{proof}
We decompose each one- and two-qubit gate inside every $\mathsf{Q}$ block into a fixed-length sequence of Clifford gates and single-qubit rotations $e^{i\theta Z}$ (up to global phase), and apply these decompositions in parallel across each gate layer.

\paragraph{Step 1. One-qubit gates.}
By the $Z$--$X$--$Z$ Euler decomposition and the identity $HZH = X$, any single-qubit unitary $u$ factors up to global phase as $u \propto e^{i\delta Z} H e^{i\beta Z} H e^{i\alpha Z}$ for some $\alpha, \beta, \delta \in \R$:
\begin{center}
    \begin{quantikz}[row sep={0.78cm,between origins}, column sep=0.38cm, align equals at=1]
        & \gate{u} & \qw
    \end{quantikz}
    \qquad$\propto$\qquad
    \begin{quantikz}[row sep={0.78cm,between origins}, column sep=0.38cm, align equals at=1]
        & \gate{e^{i\alpha Z}} & \gate{H} & \gate{e^{i\beta Z}} & \gate{H} & \gate{e^{i\delta Z}} & \qw
    \end{quantikz}
\end{center}

\paragraph{Step 2. Two-qubit diagonals.}
Since $\{I, Z \ot I, I \ot Z, Z \ot Z\}$ spans all $4 \times 4$ diagonal Hermitian matrices, every two-qubit diagonal unitary $D$ can be written as $D = e^{i\theta_0} e^{i\theta_3 Z \ot Z} (e^{i\theta_1 Z} \ot e^{i\theta_2 Z})$ for some $\theta_0, \theta_1, \theta_2, \theta_3 \in \R$. Using $\CNOT_{1 \to 2}(I \ot Z)\CNOT_{1 \to 2} = Z \ot Z$, we obtain
\begin{center}
    \begin{quantikz}[row sep={0.78cm,between origins}, column sep=0.38cm, align equals at=1.5]
        & \gate[2]{D} & \qw \\
        &             & \qw
    \end{quantikz}
    \qquad$\propto$\qquad
    \begin{quantikz}[row sep={0.78cm,between origins}, column sep=0.38cm, align equals at=1.5]
        & \gate{e^{i\theta_1 Z}} & \ctrl{1} & \qw                    & \ctrl{1} & \qw \\
        & \gate{e^{i\theta_2 Z}} & \targ{}  & \gate{e^{i\theta_3 Z}} & \targ{}  & \qw
    \end{quantikz}
\end{center}

\paragraph{Step 3. Arbitrary two-qubit gates.}
By QR elimination, any two-qubit unitary $U$ factors into at most $\binom{4}{2} = 6$ two-level unitaries\footnote{Recall, a two-level unitary on a $d$-dimensional Hilbert space is a  $d \times d$ unitary matrix that acts nontrivially on at most two computational basis states and acts as the identity on the remaining $d-2$ basis states.} $V_1, \dots, V_6$ and a two-qubit diagonal unitary $D$:
\begin{center}
    \begin{quantikz}[row sep={0.78cm,between origins}, column sep=0.38cm, align equals at=1.5]
        & \gate[2]{U} & \qw \\
        &             & \qw
    \end{quantikz}
    \qquad$=$\qquad
    \begin{quantikz}[row sep={0.78cm,between origins}, column sep=0.38cm, align equals at=1.5]
        & \gate[2]{V_1} & \gate[2]{V_2} & \gate[2,style={draw=none,fill=white}]{\cdots} & \gate[2]{V_6} & \gate[2]{D} & \qw \\
        &               &               &                                               &               &             & \qw
    \end{quantikz}
\end{center}
Each two-level unitary $V$ acts nontrivially on some pair of distinct computational basis states $\{x, y\} \subset \zo^2$ and as the identity on the remaining two basis states. There is an affine Clifford permutation $C_{\mr{aff}}$ (built from $X$, $\CNOT$, and $\mr{SWAP}$) mapping $\ket{x} \mapsto \ket{10}$ and $\ket{y} \mapsto \ket{11}$, which reduces $V$ to a controlled single-qubit unitary $\mr{ctrl}\text{-}u$. Diagonalizing $u = W D_u W^\dagger$ with $D_u = \diag(e^{i\varphi_0}, e^{i\varphi_1})$ turns $\mr{ctrl}\text{-}u$ into $(I \ot W) D' (I \ot W^\dagger)$, where $D' \coloneqq \mr{ctrl}\text{-}D_u = \diag(1, 1, e^{i\varphi_0}, e^{i\varphi_1})$ is a two-qubit diagonal:
\begin{center}
    \begin{quantikz}[row sep={0.78cm,between origins}, column sep=0.38cm, align equals at=1.5]
        & \gate[2]{V} & \qw \\
        &             & \qw
    \end{quantikz}
    \quad$=$\quad
    \begin{quantikz}[row sep={0.78cm,between origins}, column sep=0.38cm, align equals at=1.5]
        & \gate[2]{C_{\mr{aff}}} & \ctrl{1} & \gate[2]{C_{\mr{aff}}^\dagger} & \qw \\
        &                        & \gate{u} &                                & \qw
    \end{quantikz}
    \quad$=$\quad
    \begin{quantikz}[row sep={0.78cm,between origins}, column sep=0.38cm, align equals at=1.5]
        & \gate[2]{C_{\mr{aff}}} & \qw                & \gate[2]{D'} & \qw      & \gate[2]{C_{\mr{aff}}^\dagger} & \qw \\
        &                        & \gate{W^\dagger}   &              & \gate{W} &                                & \qw
    \end{quantikz}
\end{center}
Applying Step~1 to $W, W^\dagger$ and Step~2 to $D'$ (and to the final diagonal $D$) decomposes every two-qubit gate into a fixed constant number of alternating Clifford and $e^{i\theta Z}$ layers.

\paragraph{Step 4. Parallelizing across $\MH$.}
Because every gate in a single parallel layer of a $\mathsf{Q}$ block compiles into the same fixed-length template (padding any idle wire with $e^{i\cdot 0\cdot Z}$), each constant-depth $\mathsf{Q}$ block compiles into $O(1)$ alternating layers of Clifford gates and parallel single-qubit $e^{i\theta Z}$ rotations:
\begin{center}
    \begin{quantikz}[row sep={0.62cm,between origins}, column sep=0.34cm, align equals at=2.5]
        & \gate[4]{C} & \gate[2]{U_1} & \qw           & \gate[4]{C} & \qw \\
        &             &               & \gate[2]{U_3} &             & \qw \\
        &             & \gate[2]{U_2} &               &             & \qw \\
        &             &               & \qw           &             & \qw
    \end{quantikz}
    \quad$\propto$\quad
    \begin{quantikz}[row sep={0.62cm,between origins}, column sep=0.30cm, align equals at=2.5]
        & \gate[4]{C'} & \gate{e^{i\theta_{1,1} Z}} & \gate[4]{C''} & \gate{e^{i\theta_{2,1} Z}} & \gate[4,style={draw=none,fill=white}]{\cdots} & \gate[4]{C'''} & \qw \\
        &              & \gate{e^{i\theta_{1,2} Z}} &               & \gate{e^{i\theta_{2,2} Z}} &                                               &                & \qw \\
        &              & \gate{e^{i\theta_{1,3} Z}} &               & \gate{e^{i\theta_{2,3} Z}} &                                               &                & \qw \\
        &              & \gate{e^{i\theta_{1,4} Z}} &               & \gate{e^{i\theta_{2,4} Z}} &                                               &                & \qw
    \end{quantikz}
\end{center}
Collecting all global scalars into $e^{i\gamma}$ and merging adjacent Clifford blocks yields the claimed factorization, with $O(1)$ layers and $\poly(n)$ rotations in total.
\end{proof}

Let us now focus on a single rotation $e^{i\theta Z}$ in the decomposition given by \cref{lem:reduction-to-z-rotations}.
Recall that, up to a global phase, we can implement this rotation by kicking back the phase $e^{-2i\theta}$.

To see why a cyclic shift is useful here, observe that the eigenvalues of a cyclic shift on $M$ qubits are precisely the $M$th roots of unity.
In particular, one of these eigenvalues is within $\pi/M$ of $e^{-2i\theta}$.
Thus, by taking $M$ sufficiently large, we can approximate any desired phase to arbitrary precision.
Crucially, as we show in the following lemma, we can do so without increasing the $T$-depth of the controlled cyclic shift.

\begin{lemma}
\label{lem:ctrl-cyclic-shift}
For any integer $M \geq 2$, let $S_{\mr{dec}}$ denote the $M$-qubit cyclic permutation sending $j$ to $(j-1)\bmod M$ for $j \in \ZZ_M$, so that
\[
    S_{\mr{dec}}\ket{x_0, x_1, \dots, x_{M-1}} = \ket{x_1, \dots, x_{M-1}, x_0}.
\]
Both $\mr{ctrl}\text{-}S_{\mr{dec}}$ and $\mr{ctrl}\text{-}S_{\mr{dec}}^\dagger$ admit Clifford+$T$ implementations of size $O(M)$ and $T$-depth $2$.
\end{lemma}

\begin{proof}
On $\ZZ_M$, the shift $j \mapsto (j-1)\bmod M$ factors as $\sigma_2 \circ \sigma_1$, where $\sigma_1(j) \coloneqq (-j)\bmod M$ and $\sigma_2(j) \coloneqq (-1-j)\bmod M$. Each $\sigma_b$ is an involution ($\sigma_b^2 = \mr{id}$), and therefore decomposes into disjoint transpositions and fixed points. Consequently, $S_{\mr{dec}} = U_{\sigma_2} U_{\sigma_1}$, where each $U_{\sigma_b}$ is a single layer of at most $\lfloor M/2 \rfloor$ disjoint $\mr{SWAP}$ gates.

To implement $\mr{ctrl}\text{-}S_{\mr{dec}}$ controlled by a qubit $c$, fan out $c$ into $\lfloor M/2 \rfloor$ ancillas via $\CNOT$s, apply the controlled-$\mr{SWAP}$ gates of $U_{\sigma_1}$ in parallel using distinct copies of $c$, apply those of $U_{\sigma_2}$ in parallel, and uncompute the fanout. Each controlled-$\mr{SWAP}$ gate uses a single Toffoli gate flanked by $\CNOT$s:
\begin{center}
    \begin{quantikz}[row sep={0.65cm,between origins}, column sep=0.38cm, align equals at=2]
        \lstick{$c$} & \ctrl{1} & \qw \\
        \lstick{$u$} & \swap{1} & \qw \\
        \lstick{$v$} & \targX{} & \qw
    \end{quantikz}
    \qquad$=$\qquad
    \begin{quantikz}[row sep={0.65cm,between origins}, column sep=0.38cm, align equals at=2]
        \lstick{$c$} & \qw      & \ctrl{1} & \qw      & \qw \\
        \lstick{$u$} & \targ{}  & \ctrl{1} & \targ{}  & \qw \\
        \lstick{$v$} & \ctrl{-1}& \targ{}  & \ctrl{-1}& \qw
    \end{quantikz}
\end{center}
Using four ancillas, each Toffoli gate can be implemented in $T$-depth $1$~\cite{PhysRevA.87.042302}. Thus each parallel controlled-$\mr{SWAP}$ layer has $T$-depth $1$, yielding $T$-depth $2$ and size $O(M)$ in total. Reversing the order of $U_{\sigma_1}$ and $U_{\sigma_2}$ gives $\mr{ctrl}\text{-}S_{\mr{dec}}^\dagger$.
\end{proof}

By \cref{lem:ctrl-cyclic-shift}, we can implement any gate $\diag(1,e^{i\theta})$ satisfying $e^{iM\theta} = 1$ in $T$-depth $2$ via phase kickback, provided we have an eigenstate of $S_{\mr{dec}}$ with eigenvalue $e^{i\theta}$.

Now consider a circuit consisting of a constant number of alternations between Clifford circuits and parallel layers of such gates.
Given one such eigenstate for each diagonal gate, we can implement the entire circuit in constant $T$-depth.
The following lemma shows that, when $M$ is a power of two, we can prepare all of these eigenstates in parallel in $\mathsf{CQC}$.
We record this in the following lemma in slightly greater generality than we need at the moment, but will use the more general version in the following subsections.

\begin{lemma}
\label{lem:parallelize-clifford-phase}
Let $M = 2^r$ for any integer $r \geq 1$, and let $F_1, \dots, F_t$ ($t = O(1)$) be polynomial-size circuits on a register $\mathcal{X}$, each consisting of $O(1)$ alternations of Clifford circuits and parallel layers of single-qubit diagonal gates $\diag(1, e^{i\theta})$ satisfying $e^{iM\theta} = 1$.
There exist an ancilla register $\mathcal{B}$ of $\poly(n,M)$ qubits, a circuit $P_\chi = C_o D_\chi C_i$ on $\mathcal{B}$ (with $C_i, C_o \in \mathsf{C}$ and $D_\chi$ a depth-$1$ layer of single-qubit diagonal gates), and constant-$T$-depth Clifford+$T$ circuits $L_1, \dots, L_t \in \mathsf{K}$ on $\mathcal{X}\mathcal{B}$ such that, setting $\ket{\Xi}_{\mathcal{B}} \coloneqq P_\chi\ket{0}_{\mathcal{B}}$,
\[
    L_s\bigl(\ket{\varphi}_{\mathcal{X}} \ot \ket{\Xi}_{\mathcal{B}}\bigr)
    = (F_s \ket{\varphi})_{\mathcal{X}} \ot \ket{\Xi}_{\mathcal{B}}
    \qquad \forall \ket{\varphi} \in \mathcal{X},\;\; s \in \{1,\dots,t\}.
\]
Moreover, $P_\chi$ and each $L_s$ have size $\poly(n,M)$.
\end{lemma}

\begin{proof}
Consider first a single gate $P_\theta \coloneqq \diag(1, e^{i\theta})$ with $e^{iM\theta} = 1$. Define the $M$-qubit state
\[
    \ket{\chi_\theta} \coloneqq \frac{1}{\sqrt{M}} \sum_{j=0}^{M-1} e^{ij\theta} \ket{1_j},
\]
where $\ket{1_j} \in \zo^M$ is the bit string with a single $1$ in coordinate $j$. Applying $S_{\mr{dec}}$ from \cref{lem:ctrl-cyclic-shift} takes $\ket{1_j} \mapsto \ket{1_{(j-1)\bmod M}}$; reindexing by $j' = (j-1)\bmod M$ and using $e^{iM\theta} = 1$ gives $S_{\mr{dec}}\ket{\chi_\theta} = e^{i\theta}\ket{\chi_\theta}$. Therefore, $\mr{ctrl}\text{-}S_{\mr{dec}}$ implements $P_\theta$ on its control wire in $T$-depth $2$ while leaving $\ket{\chi_\theta}$ unchanged:
\begin{center}
    \begin{quantikz}[row sep={0.78cm,between origins}, column sep=0.42cm, align equals at=1.5]
        \lstick{$\ket{\psi}$}        & \ctrl{1}            & \qw \rstick{$P_\theta\ket{\psi}$} \\
        \lstick{$\ket{\chi_\theta}$} & \gate{S_{\mr{dec}}} & \qw \rstick{$\ket{\chi_\theta}$}
    \end{quantikz}
\end{center}

\paragraph{Preparing $\ket{\chi_\theta}$ in $\mathsf{CQC}$.}
Allocate an $r$-qubit register $B$, an $M$-qubit register $Y$, and an $M^2$-qubit register $P_{\mr{par}}$, all initialized to $\ket{0}$.
We construct $P_\chi = C_o D_\chi C_i$ mapping $\ket{0^r}_B\ket{0^M}_Y\ket{0^{M^2}}_{P_{\mr{par}}} \mapsto \ket{0^r}_B\ket{\chi_\theta}_Y\ket{0^{M^2}}_{P_{\mr{par}}}$.

The main step in preparing $\ket{\chi_\theta}$ is to perform the mapping $\ket{b}_B\ket{0^M}_Y \mapsto \ket{b}_B\ket{1_b}_Y$.
Conjugating by Hadamards on $Y$, it suffices to implement the diagonal unitary
\[
    \ket{b}_B\ket{y}_Y \mapsto (-1)^{y_b}\ket{b}_B\ket{y}_Y.
\]
The idea is to express $y_b = \sum_{j=0}^{M-1} y_j \ind{b = j}$ as a linear combination of parities, each of which we can compute with a Clifford circuit.

For each $j \in \{0,\dots,M-1\}$ (with binary digits $j_0,\dots,j_{r-1}$) and $S \subseteq \{0,\dots,r-1\}$, write $p_{j,S}(b) \coloneqq \bigoplus_{k \in S}(b_k \oplus j_k) \in \zo$ (with $p_{j,\emptyset} \coloneqq 0$).
Expanding the indicator $\ind{b = j} = \prod_{k=0}^{r-1} \frac{1 + (-1)^{b_k \oplus j_k}}{2} = 2^{-r}\sum_S (-1)^{p_{j,S}(b)}$ and $y_j = \frac{1 - (-1)^{y_j}}{2}$, and substituting $(-1)^u = 1 - 2u$, we obtain
\[
    y_j \ind{b = j}
    = \frac{1}{2^{r+1}} \sum_{S} \bigl((-1)^{p_{j,S}(b)} - (-1)^{y_j \oplus p_{j,S}(b)}\bigr)
    = \frac{1}{2^r} \sum_{S} \bigl((y_j \oplus p_{j,S}(b)) - p_{j,S}(b)\bigr).
\]
For every nonempty $S$, as $j$ ranges over $\zo^r$, $p_{j,S}(b) = 1$ for exactly $2^{r-1}$ indices $j$, independently of $b$.
Summing over $j \in \{0,\dots,M-1\}$ therefore gives $\sum_{j,S} p_{j,S}(b) = (2^r - 1)2^{r-1}$, and hence
\begin{equation}
\label{eq:unary-parity-phase}
    (-1)^{y_b}
    = (-i)^{2^r - 1} \prod_{j=0}^{M-1} \prod_{S \subseteq \{0,\dots,r-1\}}
    \exp\!\left(\frac{i\pi}{2^r}\bigl(y_j \oplus p_{j,S}(b)\bigr)\right).
\end{equation}
Let $C_{\mr{par}}$ denote the Clifford circuit that computes all $M^2$ parities $y_j \oplus p_{j,S}(b)$ into $P_{\mr{par}}$.
The circuit $P_\chi = C_o D_\chi C_i$ is then given by
\begin{center}
    \begin{quantikz}[row sep={0.82cm,between origins}, column sep=0.38cm]
        \lstick{$\ket{0^r}_B$}
        & \gate{H^{\ot r}}
        & \gate[3]{C_{\mr{par}}}
        & \gate{\bigotimes_k P_{2^k\theta}}
        & \gate[3]{C_{\mr{par}}^\dagger}
        & \qw
        & \targ{}
        & \qw \rstick{$\ket{0^r}_B$} \\
        \lstick{$\ket{0^M}_Y$}
        & \gate{H^{\ot M}}
        &
        & \qw
        &
        & \gate{H^{\ot M}}
        & \ctrl{-1}
        & \qw \rstick{$\ket{\chi_\theta}_Y$} \\
        \lstick{$\ket{0^{M^2}}_{P_{\mr{par}}}$}
        & \qw
        &
        & \gate{P_{\pi/2^r}^{\ot M^2}}
        &
        & \qw
        & \qw
        & \qw \rstick{$\ket{0^{M^2}}_{P_{\mr{par}}}$}
    \end{quantikz}
\end{center}
Explicitly:
\begin{enumerate}
    \item $C_i$ applies $H^{\ot r}$ to $B$ and $H^{\ot M}$ to $Y$, and computes all $M^2$ parities $y_j \oplus p_{j,S}(b)$ into $P_{\mr{par}}$ using $\CNOT$s from $B, Y$ and $X$ gates for the constant bits $\bigoplus_{k \in S} j_k$.
    \item $D_\chi$ applies $\bigotimes_{k=0}^{r-1} \diag(1, e^{i 2^k \theta})$ on $B$ (imparting $e^{ib\theta}$ on $\ket{b}_B$, commuting with the preceding $\CNOT$s since $B$ acts only as controls), applies $\diag(1, e^{i\pi/2^r})$ on every qubit of $P_{\mr{par}}$ in parallel, and absorbs the global scalar $(-i)^{2^r - 1}$ into one of these single-qubit gates.
    \item $C_o$ uncomputes $P_{\mr{par}}$ back to $\ket{0^{M^2}}$, applies $H^{\ot M}$ to $Y$, and uncomputes $B$ from $Y$ by applying $\CNOT_{Y_j \to B_k}$ for every pair $(j,k)$ with $j_k = 1$.
\end{enumerate}
By \eqref{eq:unary-parity-phase}, just before the final $H^{\ot M}$ on $Y$ the state on $BY$ is
\[
    \frac{1}{\sqrt{M \cdot 2^M}} \sum_{b=0}^{M-1} e^{ib\theta} \ket{b}_B \sum_{y \in \zo^M} (-1)^{y_b} \ket{y}_Y.
\]
Applying $H^{\ot M}$ to $Y$ maps this to $M^{-1/2}\sum_{b=0}^{M-1} e^{ib\theta}\ket{b}_B\ket{1_b}_Y$. On each branch $\ket{b}_B\ket{1_b}_Y$, the unique $1$ in $Y$ sits at coordinate $b$, so the final $\CNOT$s XOR $b_k$ into $B_k$ and reset $B$ to $\ket{0^r}$, leaving $\ket{\chi_\theta}_Y$. The total gate count is $O(M^2 \log M)$.

\paragraph{Combining all $t$ circuits.}
Allocate a separate register for every single-qubit diagonal gate appearing across $F_1, \dots, F_t$, and prepare all corresponding states $\ket{\chi_\theta}$ in parallel using a single circuit $P_\chi = C_o D_\chi C_i$. Collect all of these registers, their reset $B$ and $P_{\mr{par}}$ ancillas, and the ancillas needed by \cref{lem:ctrl-cyclic-shift} into $\mathcal{B}$. Each $L_s \in \mathsf{K}$ executes the Clifford blocks of $F_s$ directly on $\mathcal{X}$ and executes each parallel diagonal layer by running \cref{lem:ctrl-cyclic-shift} in parallel on the corresponding $\ket{\chi_\theta}$ registers. Since $F_s$ has $O(1)$ diagonal layers and every register in $\mathcal{B}$ returns to its initial state on every input $\ket{\varphi} \in \mathcal{X}$, each $L_s$ has $O(1)$ $T$-depth and polynomial size.
\end{proof}

We are now ready to prove that $\MH \subseteq_\eps \mathsf{CQKQC}$.
The only approximation we need to make is to round each phase $e^{-2i\theta}$ arising from \cref{lem:reduction-to-z-rotations} to the nearest $M$th root of unity.
We can then implement the resulting circuit exactly using \cref{lem:parallelize-clifford-phase}.

\begin{corollary}
\label{cor:MH-approx-cqkqc}
For every $U \in \MH$ and every $\eps \in (0,1)$, there exists a unitary $U'$ with $\norm{U' - U}_{\mr{op}} \leq \eps$ that is implemented exactly by a circuit $V' \in \mathsf{CQKQC}$ of size $\poly(n, 1/\eps)$ using $\poly(n, 1/\eps)$ ancillas initialized to and returned to $\ket{0}$.
\end{corollary}

\begin{proof}
By \cref{lem:reduction-to-z-rotations}, write $U = e^{i\gamma} U_0$ with $m = \poly(n)$ rotations $e^{i\theta_\ell Z}$ across $O(1)$ parallel layers (padding with $e^{i\cdot 0\cdot Z}$ if needed so $m \geq 1$). Rewriting each $e^{i\theta_\ell Z} = e^{i\theta_\ell}\diag(1, e^{-2i\theta_\ell})$ and collecting the scalars into $e^{i\gamma'}$ expresses $U$ as $e^{i\gamma'}$ times $O(1)$ alternations of Clifford circuits and parallel layers of $m$ gates $\diag(1, e^{i\varphi_\ell})$.

Set $M \coloneqq 2^{\lceil \log_2(\pi m/\eps) \rceil} = O(m/\eps)$ and round each $\varphi_\ell$ to the nearest multiple $\bar{\varphi}_\ell \in (2\pi/M)\ZZ$, so that $|\bar{\varphi}_\ell - \varphi_\ell| \leq \pi/M \leq \eps/m$. Let $F$ be the rounded circuit (without the global scalar $e^{i\gamma'}$) and set $U' \coloneqq e^{i\gamma'} F$. By a telescoping sum and unitary invariance of the operator norm,
\[
    \norm{U' - U}_{\mr{op}}
    \leq \sum_{\ell=1}^m \norm{\diag(1, e^{i\bar{\varphi}_\ell}) - \diag(1, e^{i\varphi_\ell})}_{\mr{op}}
    = \sum_{\ell=1}^m |e^{i\bar{\varphi}_\ell} - e^{i\varphi_\ell}|
    \leq \sum_{\ell=1}^m |\bar{\varphi}_\ell - \varphi_\ell|
    \leq \eps.
\]
Applying \cref{lem:parallelize-clifford-phase} to $F$ (with $t = 1$) gives an ancilla register $\mathcal{B}$, a preparation circuit $P_\chi = C_o D_\chi C_i$ on $\mathcal{B}$, and $L \in \mathsf{K}$ satisfying $L(\ket{\psi} \ot P_\chi\ket{0}) = (F\ket{\psi}) \ot P_\chi\ket{0}$. Setting $\tilde{D}_\chi \coloneqq e^{i\gamma'} D_\chi$ (absorbing $e^{i\gamma'}$ into one single-qubit gate), the circuit
\[
    V' \coloneqq P_\chi^\dagger L (C_o \tilde{D}_\chi C_i)
    = \underbrace{C_i^\dagger}_{\mathsf{C}}\,
      \underbrace{D_\chi^\dagger}_{\mathsf{Q}}\,
      \underbrace{(C_o^\dagger L C_o)}_{\mathsf{K}}\,
      \underbrace{\tilde{D}_\chi}_{\mathsf{Q}}\,
      \underbrace{C_i}_{\mathsf{C}}
    \;\in\; \mathsf{CQKQC}
\]
has size $\poly(n, 1/\eps)$ and implements $U'$ with all ancillas returned to $\ket{0}$.
\end{proof}

\subsection{The exact simulation}

In \cref{cor:MH-approx-cqkqc}, we approximated $U \in \MH$ by rounding each rotation angle to one that we could implement exactly via phase kickback.
The key observation is that, although these rotations occur in different layers of the circuit, we can encode all of the rounding errors in a single layer of single-qubit rotations acting on ancillas.
We will show how to use this observation to construct a block encoding of $U$ with amplitude exactly $1/2$.
A single round of amplitude amplification then suffices to implement $U$ exactly, at the cost of just one additional $\mathsf{QK}$ block.

To perform amplitude amplification, we will need to reflect about the all-zero state on $a = \poly(n)$ qubits.
The following lemma shows how to implement this reflection in a form to which we can apply \cref{lem:parallelize-clifford-phase}.

\begin{lemma}
\label{lem:zero-reflection}
For any integer $a \geq 1$, the reflection $R_0 \coloneqq 2\ket{0^a}\bra{0^a} - I$ can be implemented by a circuit of size $O(a \log a)$ consisting of $3$ parallel layers of single-qubit diagonal gates $\diag(1, e^{i\theta})$ with $e^{iM\theta} = 1$, where $M = 2^{\lceil \log_2(a+1)\rceil + 1} \leq 4a$, interleaved with Clifford circuits, using $O(a \log a)$ ancillas initialized to and returned to $\ket{0}$.
\end{lemma}

\begin{proof}
The idea is to reduce the reflection about $\ket{0^a}$ to a reflection about the all-zero state on just $\ell \coloneqq \lceil \log_2(a+1) \rceil$ qubits.
To do so, we encode the Hamming weight of the input in an $\ell$-qubit register $F$.
Since $a < 2^\ell \leq 2a$, we can afford to compute all $2^\ell-1 = O(a)$ nonempty parities of this register.

For each weight $w \in \{0,\dots,a\}$, we use the encoding
\[
    \ket{f_w} \coloneqq \bigotimes_{j=1}^\ell
    \frac{\ket{0} + e^{2\pi i w / 2^j}\ket{1}}{\sqrt{2}}.
\]
The key property is that $\ket{f_0} = \ket{+}^{\ot \ell}$ is orthogonal to every $\ket{f_w}$ with $w>0$.
Indeed, write $w = 2^v u$ with $u$ odd. Since $w < 2^\ell$, we have $v+1 \leq \ell$. Qubit $v+1$ has relative phase $e^{i\pi u} = -1$ and is therefore in the state $\ket{-}$.
Thus, reflecting about $\ket{f_0}$ fixes the encoding of weight zero and negates every other encoding.

We implement $R_0$ in three steps, using $M=2^{\ell+1}$.
\begin{enumerate}
    \item \emph{Encode the Hamming weight in $F$.}
    To map $\ket{x}\ket{0^\ell}$ to $\ket{x}\ket{f_{|x|}}$, first apply $H^{\ot \ell}$ to $F$.
    By the definition of $\ket{f_{|x|}}$, the phase we need on each basis state $\ket{x}\ket{b}$ has exponent
    \[
        2\pi i\, |x| \sum_{j=1}^\ell \frac{b_j}{2^j}
        = \sum_{k=1}^a \sum_{j=1}^\ell \frac{2\pi i}{2^{j+1}}
          \bigl(x_k + b_j - (x_k \oplus b_j)\bigr),
    \]
    where we used $2x_k b_j = x_k + b_j - (x_k \oplus b_j)$.
    Compute the $a\ell$ parities $x_k \oplus b_j$ into fresh ancillas using $\CNOT$s.
    Collecting the terms for each wire gives a single layer of diagonal gates with angles in $(2\pi/M)\ZZ$.
    Apply this layer and uncompute the parities.

    \item \emph{Reflect about $\ket{f_0}$ on $F$.}
    Conjugating by $H^{\ot \ell}$ reduces this to reflecting about $\ket{0^\ell}$.
    For $S \subseteq [\ell]$, write $p_S(b) \coloneqq \bigoplus_{j \in S} b_j$. Then
    \[
        \sum_{\emptyset \ne S \subseteq [\ell]} p_S(b)
        = 2^{\ell-1}\ind{b \ne 0^\ell}.
    \]
    Indeed, all parities vanish for $b=0^\ell$. Otherwise, choose $j$ with $b_j=1$.
    Toggling membership of $j$ reverses the parity, so exactly half of the $2^\ell$ subsets have odd parity. The empty set contributes zero.
    Compute all nonempty parities into ancillas using $\CNOT$s, apply $\diag(1,e^{-2\pi i/2^\ell})$ to each ancilla in parallel, and uncompute.
    The resulting phase is $+1$ for $b=0^\ell$ and $e^{-i\pi}=-1$ otherwise.

    \item \emph{Uncompute $F$.}
    Invert Step~1 to return $F$ to $\ket{0^\ell}$.
    Since $|x|=0$ exactly when $x=0^a$, the phase from Step~2 leaves the data in $R_0\ket{x}$.
\end{enumerate}
Each step uses $O(a\log a)$ gates and ancillas and one parallel diagonal layer, giving $3$ diagonal layers in total.
\end{proof}

We are now ready to prove that $\MH \subseteq \mathsf{CQKQKQC}$.
Replacing each $\mathsf{K}$ by $\mathsf{CQCQC}$ using \cref{lem:k-in-cqcqc} gives $12$ alternations in the middle $\mathsf{QKQKQ}$ circuit.
The outer Clifford circuits for preparing and uncomputing the phase kickback states add two more, giving $\MH = \MH_{14}$.

\begin{lemma}
\label{lem:MH-in-cqkqkqc}
Every $U \in \MH$ can be implemented exactly by a polynomial-size circuit $V \in \mathsf{CQKQKQC}$ using $\poly(n)$ ancillas initialized to and returned to $\ket{0}$.
\end{lemma}

\begin{proof}
By \cref{lem:reduction-to-z-rotations}, write $U = e^{i\gamma} U_0$, where $U_0$ alternates $O(1)$ Clifford blocks with parallel layers of single-qubit rotations $e^{i\theta_\ell Z}$.
Let $m = \poly(n)$ be the total number of rotations, adding an identity rotation if necessary so that $m \geq 1$.

We will construct a block encoding of each of the $m$ rotations separately.
Since their amplitudes multiply, we want each amplitude to be close to $1$.
An amplitude of at least $1-1/(2m)$ per rotation suffices, since $(1-1/(2m))^m \geq 1/2$ by Bernoulli's inequality.

We will correct each rounding error $\delta_\ell \geq 0$ by combining two fixed rotations $e^{\pm i\alpha Z}$.
Step~1 will show that the loss in amplitude is at most $\alpha^2/2 + \delta_\ell/\alpha$.
To make both terms $O(1/m)$, we choose $\alpha$ of order $m^{-1/2}$ and a grid spacing of order $m^{-3/2}$.
Specifically, set $M_0 \coloneqq 2^{\lceil \log_2(8\sqrt{m})\rceil} \geq 8\sqrt{m}$ and $\alpha \coloneqq 2\pi/M_0 \leq \pi/4$.
Rounding each $\theta_\ell$ down to the nearest multiple of $2\pi/M_0^3$ gives
\[
    \theta_\ell = \bar{\theta}_\ell + \delta_\ell,
    \qquad \bar{\theta}_\ell \in \frac{2\pi}{M_0^3}\ZZ,
    \qquad 0 \leq \delta_\ell < \frac{2\pi}{M_0^3} = \frac{\alpha}{M_0^2}.
\]

\paragraph{Step 1. Block-encoding each residual rotation with two ancillas.}
For each rotation $\ell \in \{1,\dots,m\}$ acting on wire $d_\ell$, introduce two fresh ancillas $p_\ell, q_\ell$ and define
\[
    W_{\alpha,\ell} \coloneqq e^{-i\alpha Z_{p_\ell} Z_{q_\ell} Z_{d_\ell}},
    \qquad
    D_{t_\ell} \coloneqq e^{i t_\ell (Z_{p_\ell} + Z_{q_\ell})/2}.
\]
The gate $W_{\alpha,\ell}$ applies $e^{i\alpha Z}$ to the data qubit if the ancillas have odd parity and $e^{-i\alpha Z}$ if they have even parity.
Varying $t_\ell$ lets us adjust the relative contributions of these rotations to obtain $e^{i\delta_\ell Z}$ in the block encoding.
\begin{center}
    \begin{quantikz}[row sep={0.68cm,between origins}, column sep=0.36cm, align equals at=2]
        \lstick{$p_\ell$} & \gate[3]{W_{\alpha,\ell}} & \qw \\
        \lstick{$q_\ell$} &                           & \qw \\
        \lstick{$d_\ell$} &                           & \qw
    \end{quantikz}
    \qquad$= e^{-i\alpha}$\qquad
    \begin{quantikz}[row sep={0.68cm,between origins}, column sep=0.36cm, align equals at=2]
        \lstick{$p_\ell$} & \ctrl{2} & \qw      & \qw                      & \qw      & \ctrl{2} & \qw \\
        \lstick{$q_\ell$} & \qw      & \ctrl{1} & \qw                      & \ctrl{1} & \qw      & \qw \\
        \lstick{$d_\ell$} & \targ{}  & \targ{}  & \gate{\diag(1, e^{2i\alpha})} & \targ{}  & \targ{}  & \qw
    \end{quantikz}
\end{center}
The gate $D_{t_\ell}$ fixes $\ket{01}$ and $\ket{10}$ and gives $\ket{00}$ and $\ket{11}$ the phases $e^{it_\ell}$ and $e^{-it_\ell}$, respectively.
Thus, in the $\ket{++}$ matrix element of $W_{\alpha,\ell} D_{t_\ell}$, the odd- and even-parity terms have weights $\tfrac12$ and $\tfrac12\cos t_\ell$, respectively.
Writing $u_\ell \coloneqq \tan^2(t_\ell/2)$, we obtain
\[
    \bra{++} W_{\alpha,\ell} D_{t_\ell} \ket{++}
    = \frac{e^{i\alpha Z_{d_\ell}} + \cos t_\ell \, e^{-i\alpha Z_{d_\ell}}}{2}
    = \frac{\cos\alpha\, I + i u_\ell \sin\alpha\, Z_{d_\ell}}{1 + u_\ell}.
\]
To match the ratio of the $iZ_{d_\ell}$ and $I$ coefficients, choose $t_\ell \in [0,\pi)$ so that $u_\ell \tan\alpha = \tan\delta_\ell$. Then
\[
    \bra{++} W_{\alpha,\ell} D_{t_\ell} \ket{++} = r_{\delta_\ell}\, e^{i\delta_\ell Z_{d_\ell}},
    \qquad
    r_{\delta_\ell} \coloneqq \frac{\cos\alpha}{(1 + u_\ell)\cos\delta_\ell}.
\]
Since $\tan$ is convex on $[0,\alpha]$ and $\tan 0=0$, we have $u_\ell = \tan\delta_\ell/\tan\alpha \leq \delta_\ell/\alpha$.
Using $\cos\alpha < \cos\delta_\ell \leq 1$ and $1-\cos\alpha \leq \alpha^2/2$, we obtain the promised bound
\[
    0 < 1-r_{\delta_\ell}
    \leq 1-\frac{\cos\alpha}{1+u_\ell}
    \leq \frac{\alpha^2}{2}+\frac{\delta_\ell}{\alpha}
    < \frac{2\pi^2+1}{M_0^2}
    < \frac{21}{M_0^2}
    < \frac{1}{2m}.
\]

\paragraph{Step 2. Global block encoding with amplitude $1/2$ and exact amplification.}
Let $W$ be obtained from $U_0$ by replacing each $e^{i\theta_\ell Z_{d_\ell}}$ with $e^{i\bar{\theta}_\ell Z_{d_\ell}} W_{\alpha,\ell}$.
Crucially, each $D_{t_\ell}$ commutes with every gate in $W$, since only the diagonal gate $W_{\alpha,\ell}$ touches its pair of ancillas.
These pairs are disjoint, so we can apply all $m$ corrections in parallel in a single layer of single-qubit rotations at the beginning of the computation.
Applying Step~1 to each pair in circuit order, we obtain
\[
    \bra{+}^{\ot 2m} W
    \left(\bigotimes_{\ell=1}^m D_{t_\ell}\right)
    \ket{+}^{\ot 2m}
    = \rho U_0,
    \qquad
    \rho \coloneqq \prod_{\ell=1}^m r_{\delta_\ell}.
\]
By Step~1 and Bernoulli's inequality,
\[
    1 > \rho > \left(1-\frac{1}{2m}\right)^m \geq \frac{1}{2}.
\]
We can now decrease the amplitude to exactly $1/2$ using a single additional ancilla qubit $p_*$.
We will also use this qubit to restore the global phases.
Writing $e^{i\bar{\theta}_\ell Z} = e^{i\bar{\theta}_\ell}\diag(1,e^{-2i\bar{\theta}_\ell})$ and using the circuit identity in Step~1 gives
\[
    W = e^{i\beta}\tilde{W},
    \qquad \beta \coloneqq \sum_{\ell=1}^m (\bar{\theta}_\ell - \alpha).
\]
Here $\tilde{W}$ alternates $O(1)$ Clifford blocks with parallel layers of single-qubit diagonal gates $\diag(1,e^{i\theta})$ satisfying $e^{iM_0^3\theta}=1$.
Choose $t_* \coloneqq \arccos(1/(2\rho))$ and set $D_{t_*} \coloneqq e^{i(\gamma+\beta)} e^{it_* Z_{p_*}}$.
Then $\bra{+}D_{t_*}\ket{+} = e^{i(\gamma+\beta)}/(2\rho)$.
Since $\tilde{W}$ does not act on $p_*$, we can include $D_{t_*}$ in the same parallel layer as the other corrections.
Define
\[
    D \coloneqq D_{t_*} \ot \bigotimes_{\ell=1}^m D_{t_\ell},
    \qquad
    A \coloneqq \tilde{W} D = D\tilde{W}.
\]
Let $P$ consist of all $a_P \coloneqq 2m+1$ ancillas and write $H_P \coloneqq H^{\ot a_P}$.
For the data register $\mathcal{D}$, define $J\ket{\psi} \coloneqq \ket{\psi}_{\mathcal{D}} \ot \ket{0^{a_P}}_P$ and $J_+ \coloneqq (I_{\mathcal{D}} \ot H_P)J$.
Combining the two matrix elements gives
\[
    J_+^\dagger A J_+
    = \bra{+}D_{t_*}\ket{+}\, e^{-i\beta}\rho U_0
    = \tfrac{1}{2} e^{i\gamma} U_0
    = \tfrac{1}{2} U.
\]

To amplify this block, reflect about the subspace in which $P$ is in $\ket{+}^{\ot a_P}$.
The reflection $R \coloneqq 2J_+J_+^\dagger-I = I_{\mathcal{D}}\ot H_P R_0 H_P$ satisfies
\[
    R A J_+ = J_+ U - A J_+,
    \qquad
    R A^\dagger J_+ = J_+ U^\dagger - A^\dagger J_+.
\]
Since $R J_+ = J_+$, these identities show that one round of amplitude amplification suffices. Indeed,
\[
    -A R A^\dagger R A J_+
    = -A R (A^\dagger J_+ U - J_+)
    = -A \bigl((J_+U^\dagger - A^\dagger J_+)U - J_+\bigr)
    = J_+ U.
\]
Using $J_+ = H_P J$ and commuting $D$ past $\tilde{W}$, we can group all the corrections into three layers. We obtain
\begin{equation}
\label{eq:amplified-factorization}
    J U = -H_P A R A^\dagger R A H_P J
    = -H_P D \, (\tilde{W} R) \, D^\dagger \, (\tilde{W}^\dagger R \tilde{W}) \, D H_P J.
\end{equation}

\paragraph{Step 3. Compiling into $\mathsf{CQKQKQC}$.}
We will use the same phase kickback states to implement both parenthesized circuits in \eqref{eq:amplified-factorization} in constant $T$-depth.
By \cref{lem:zero-reflection}, we can implement $R$ by a circuit $\tilde{R}$ on $P$ and a register $\mathcal{W}$ of $O(a_P \log a_P)$ ancillas initialized to and returned to $\ket{0}$.
On $\mathcal{X} \coloneqq \mathcal{D} \ot P \ot \mathcal{W}$, define
\[
    F_1 \coloneqq \tilde{W}^\dagger \tilde{R} \tilde{W},
    \qquad
    F_2 \coloneqq \tilde{W} \tilde{R}.
\]
We can take $M \coloneqq M_0^3 = O(m^{3/2})$ for both circuits.
Indeed, the denominator in \cref{lem:zero-reflection} is a power of two bounded by $4a_P = 8m+4 < M_0^3$, so it divides $M_0^3$.
Thus both $F_1$ and $F_2$ consist of $O(1)$ alternations of Clifford circuits and parallel layers of single-qubit diagonal gates $\diag(1,e^{i\theta})$ with $e^{iM\theta}=1$.

Apply \cref{lem:parallelize-clifford-phase} to $F_1$ and $F_2$ to obtain a preparation circuit $P_\chi = C_o D_\chi C_i$ on $\mathcal{B}$ and constant-$T$-depth circuits $L_1,L_2 \in \mathsf{K}$ on $\mathcal{X}\mathcal{B}$.
Define
\[
    V \coloneqq -H_P P_\chi^\dagger D L_2 D^\dagger L_1 D P_\chi H_P.
\]
Since $L_1$ and $L_2$ implement $F_1$ and $F_2$ while leaving $\ket{\Xi}_{\mathcal{B}} = P_\chi\ket{0}_{\mathcal{B}}$ unchanged, we can prepare this state once at the beginning and uncompute it at the end.
Both $F_1$ and $F_2$ return $\mathcal{W}$ to $\ket{0}$, so \eqref{eq:amplified-factorization} implies that $V$ implements $U$ exactly and returns all ancillas to $\ket{0}$.
Since $M = \poly(n)$, the gate and ancilla counts are polynomial in $n$.

It remains to verify that $V \in \mathsf{CQKQKQC}$.
The gates of $P_\chi$ act on $\mathcal{B}$ and hence commute with $H_P$ and $D$ on $P$.
We can therefore apply $D_\chi$ and $D$ in parallel, absorb the global sign into one diagonal gate, and absorb $C_o$ and $C_o^\dagger$ into the adjacent $\mathsf{K}$ blocks without increasing their $T$-depth.
This gives
\[
    V = \underbrace{(H_P C_i^\dagger)}_{\mathsf{C}}\,
        \underbrace{(-D_\chi^\dagger D)}_{\mathsf{Q}}\,
        \underbrace{(C_o^\dagger L_2)}_{\mathsf{K}}\,
        \underbrace{D^\dagger}_{\mathsf{Q}}\,
        \underbrace{(L_1 C_o)}_{\mathsf{K}}\,
        \underbrace{(D D_\chi)}_{\mathsf{Q}}\,
        \underbrace{(C_i H_P)}_{\mathsf{C}}
    \;\in\; \mathsf{CQKQKQC}. 
\]

Finally, if the original circuit has total $\mathsf{Q}$-depth $d$, then
\cref{lem:reduction-to-z-rotations} gives $O(nd)$ rotations in $O(d)$ layers.
The two reflections contribute only six additional diagonal layers by \cref{lem:zero-reflection}.
Since phase kickback uses $T$-depth $2$ per diagonal layer and $M=O(m^{3/2})$, both $\mathsf{K}$ blocks have $T$-depth $O(d)$ and the overall width is $\poly(n,d)$.
\end{proof}

\subsection{Achieving exponentially small error}

Let us return to the approximate simulation of \cref{cor:MH-approx-cqkqc}.
Recall that we approximated each desired phase by an eigenvalue of a cyclic shift.
Since the eigenvalues of a cyclic shift on $M$ qubits are precisely the $M$th roots of unity, we used a shift on $\Theta(1/\delta)$ qubits just to approximate a single phase to within $\delta$.

The Solovay--Kitaev theorem gives us a much more efficient way to approximate phases.
Indeed, we can approximate any desired phase to within $\delta$ by an eigenvalue of a single-qubit Clifford+$T$ circuit of length $\polylog(1/\delta)$.
The difficulty, of course, is that such a circuit need not have constant $T$-depth.
The trick is to apply all of the gates in parallel, each on a different qubit, and then cyclically permute the qubits.
We will show that the resulting unitary still has the desired eigenvalue and, moreover, that we can choose the corresponding eigenstate to be a product state.
We can therefore prepare and uncompute this state with one layer of single-qubit gates each, eliminating the two outer Clifford circuits from our first simulation.
This gives $\MH \subseteq_\eps \mathsf{QKQ}$ and hence, by \cref{lem:k-in-cqcqc}, $\MH \subseteq_\eps \MH_6$.
Moreover, we can now achieve exponentially small error using only polynomially many ancillas.

\begin{lemma}
\label{lem:MH-approx-qkq}
For every $U \in \MH$ and every $\eps \in (0,1)$, there exists a unitary $U'$ with $\norm{U' - U}_{\mr{op}} \leq \eps$ that is implemented exactly by a circuit $V' \in \mathsf{QKQ}$ of size $\poly(n,\log(1/\eps))$ using $\poly(n,\log(1/\eps))$ ancillas initialized to and returned to $\ket{0}$.
\end{lemma}

\begin{proof}
Let us first see how to approximate a single gate $\diag(1,e^{i\varphi})$ to within $\delta \in (0,1)$.

\paragraph{Step 1. Approximating $e^{i\varphi}$ by an eigenvalue.}
A natural idea is to use the Solovay--Kitaev theorem to approximate $e^{i\varphi Z}$, which has $e^{i\varphi}$ as an eigenvalue.
There is a small subtlety here.
When we approximate a single-qubit gate by a Clifford+$T$ circuit, we typically allow an arbitrary global phase.
In our application, this phase matters, since it too gets kicked back onto the data qubit.

Fortunately, since $XZX = -Z$, we can write
\[
    e^{i\varphi Z} = e^{i\varphi Z/2} X e^{-i\varphi Z/2} X.
\]
Thus, it suffices to approximate $e^{i\varphi Z/2}$ up to a global phase, as this phase will cancel when we apply the adjoint.
By the Solovay--Kitaev theorem, we can do this with a circuit $G$ of length $\polylog(1/\delta)$ over $\{H,T,T^\dagger\}$.\footnote{We apply the theorem to the inverse-closed set $\{\pm iH,\,\pm e^{-i\pi/8}T,\,\pm e^{i\pi/8}T^\dagger\}$, which generates a dense subgroup of $SU(2)$, and collect the phases into $e^{i\eta}$.}
More precisely, for some $\eta \in \R$, we have
\[
    \norm{e^{i\eta}G - e^{i\varphi Z/2}}_{\mr{op}} \leq \delta/2.
\]
Let $B \coloneqq G X G^\dagger X$.
By the triangle inequality and unitary invariance of the operator norm,
\[
    \norm{B - e^{i\varphi Z}}_{\mr{op}}
    \leq 2\norm{e^{i\eta}G - e^{i\varphi Z/2}}_{\mr{op}}
    \leq \delta.
\]
In particular,
\[
    \norm{(B-e^{i\varphi}I)\ket{0}}
    = \norm{(B-e^{i\varphi Z})\ket{0}}
    \leq \delta.
\]
Expanding $\ket{0}$ in an orthonormal eigenbasis of $B$, we see that the square of the left-hand side is a weighted average of $|\lambda-e^{i\varphi}|^2$ over the eigenvalues $\lambda$ of $B$.
Hence, at least one such $\lambda$ satisfies $|\lambda-e^{i\varphi}| \leq \delta$.

\paragraph{Step 2. Implementing $\diag(1,\lambda)$ in constant $T$-depth.}
Write $B = G_{L-1} \cdots G_0$, where each $G_j \in \{H,T,T^\dagger,X\}$ and $L = \polylog(1/\delta)$.
Let $\ket{v_0}$ be a normalized eigenvector of $B$ with eigenvalue $\lambda$.
Imagine running $B$ on $\ket{v_0}$, and let $\ket{v_j}$ be the state just before we apply $G_j$.
Then
\[
    G_j\ket{v_j} = \ket{v_{j+1}} \quad (0 \leq j < L-1),
    \qquad
    G_{L-1}\ket{v_{L-1}} = \lambda\ket{v_0}.
\]

What happens if we give each gate $G_j$ its own input qubit in the state $\ket{v_j}$?
Applying all $L$ gates in parallel simply shifts the states cyclically and introduces a phase of $\lambda$.
We can undo the shift while keeping the phase.
Indeed, setting $\ket{\xi} \coloneqq \ket{v_0} \ot \cdots \ot \ket{v_{L-1}}$, we have
\[
    \ket{\xi}
    \xrightarrow{\;\bigotimes_{j=0}^{L-1} G_j\;}
    \lambda \ket{v_1} \ot \cdots \ot \ket{v_{L-1}} \ot \ket{v_0}
    \xrightarrow{\;S_{\mr{dec}}^\dagger\;}
    \lambda \ket{\xi}.
\]
Controlling both operations on the data qubit thus implements $\diag(1,\lambda)$ by phase kickback.
\begin{center}
    \begin{quantikz}[row sep={0.88cm,between origins}, column sep=0.45cm, align equals at=1.5]
        \lstick{$\ket{\psi}$} & \ctrl{1}                         & \ctrl{1}                        & \qw \rstick{$\diag(1,\lambda)\ket{\psi}$} \\
        \lstick{$\ket{\xi}$}  & \gate{\bigotimes_{j=0}^{L-1}G_j} & \gate{S_{\mr{dec}}^\dagger} & \qw \rstick{$\ket{\xi}$}
    \end{quantikz}
\end{center}

To control the first layer, we fan out the data qubit to $L$ ancillas using $\CNOT$s, apply the controlled gates in parallel, and uncompute the fanout.
Each controlled gate has $T$-depth at most $3$.
A controlled-$X$ is a $\CNOT$.
For a controlled-$T^{\pm 1}$, we compute the AND of the two bits into a fresh ancilla using a Toffoli gate, apply $T^{\pm 1}$ to the ancilla, and uncompute, for a total $T$-depth of $3$.
Finally, writing $V = (SH)T(SH)^\dagger$, we have $H = V Z V^\dagger$.
Thus, conjugating a $\CZ$ gate by $V$ on the target qubit gives a controlled-$H$ of $T$-depth $2$.

By \cref{lem:ctrl-cyclic-shift}, the controlled cyclic shift has $T$-depth $2$.
Altogether, the circuit has $T$-depth at most $5$ and uses $O(L)$ gates and ancillas.

\paragraph{Step 3. Assembling the $\mathsf{QKQ}$ circuit.}
By \cref{lem:reduction-to-z-rotations} and the identity $e^{i\theta Z} = e^{i\theta}\diag(1,e^{-2i\theta})$, we can write $U = e^{i\gamma} U_0$, where $U_0$ alternates $O(1)$ Clifford blocks with parallel layers of gates $\diag(1,e^{i\varphi_\ell})$.
Let $m = \poly(n)$ be the total number of such gates, adding an identity gate if necessary so that $m \geq 1$.

Apply Steps~1 and~2 to each of these gates with $\delta = \eps/m$, and let $\lambda_\ell$ and $\ket{\xi_\ell}$ denote the corresponding eigenvalues and product states.
Let $U'$ be obtained from $U$ by replacing each $\diag(1,e^{i\varphi_\ell})$ with $\diag(1,\lambda_\ell)$.
By a telescoping sum and unitary invariance of the operator norm,
\[
    \norm{U'-U}_{\mr{op}}
    \leq \sum_{\ell=1}^m |\lambda_\ell-e^{i\varphi_\ell}|
    \leq m\delta = \eps.
\]

Since each $\ket{\xi_\ell}$ is a product state, a single layer $P$ of single-qubit gates suffices to prepare all of them in parallel.
Given these states, we can implement each diagonal layer in constant $T$-depth by running the circuits from Step~2 in parallel.
Together with the Clifford blocks of $U_0$, this gives a circuit $K \in \mathsf{K}$.
Each diagonal gate uses only $\polylog(m/\eps)$ gates and ancillas, so the total size and number of ancillas are both $\poly(n,\log(1/\eps))$.

Since phase kickback leaves the states $\ket{\xi_\ell}$ unchanged, we can uncompute them all at the end by applying $P^\dagger$.
Absorbing $e^{i\gamma}$ into a single gate of the initial preparation layer, we conclude that $U'$ is implemented exactly, with all ancillas returned to $\ket{0}$, by
\[
    V' \coloneqq P^\dagger K (e^{i\gamma} P) \in \mathsf{QKQ}. 
\]
Since $m=O(nd)$ and each of the $O(d)$ diagonal layers can be implemented in $T$-depth at most $5$, the circuit $K$ has $T$-depth $O(d+1)$ and the overall width is $\poly(n,d,\log(1/\eps))$.
\end{proof}

\printbibliography[heading=bibintoc]
\end{document}

%% file: intermediate-measurements.tex
\begingroup
\color{black}
\colorlet{feedback}{circuitblue}
\begin{tikzpicture}[
    x=1cm,y=1cm,
    quantum/.style={line width=.55pt},
    classical/.style={feedback wire,draw=feedback,-{Latex[length=1.9mm,width=1.75mm]}},
    block/.style={draw,fill=white,line width=.6pt,minimum width=10mm,
        minimum height=24mm,inner sep=0pt},
    note/.style={font=\footnotesize,inner sep=2pt},
    pics/meter/.style={code={
        \draw[quantum,fill=white] (-.325,-.285) rectangle (.325,.285);
        \draw[quantum] (-.23,-.085) arc[start angle=180,end angle=0,
            x radius=.23cm,y radius=.165cm];
        \draw[quantum,-{Latex[length=1.15mm,width=.9mm]}]
            (0,-.16) -- (.145,.205);
    }},
    pics/laptop/.style={code={
        \draw[draw=feedback,fill=feedback!9,line width=.65pt,rounded corners=1.1pt]
            (-.80,-.58) rectangle (.80,.64);
        \draw[draw=feedback,fill=white,line width=.4pt]
            (-.71,-.485) rectangle (.71,.515);
        \fill[feedback] (0,.578) circle (.55pt);
        \draw[draw=feedback,fill=feedback!10,line width=.6pt,line join=round]
            (-.80,-.58) -- (-.98,-.735) -- (-.90,-.80)
            -- (.90,-.80) -- (.98,-.735) -- (.80,-.58) -- cycle;
        \draw[draw=feedback,line width=.4pt] (-.98,-.735) -- (.98,-.735);
        \fill[feedback] (-.19,-.58) -- (-.15,-.64) -- (.15,-.64) -- (.19,-.58) -- cycle;
    }},
    pics/bundle/.style={code={\draw[quantum] (-.07,-.135) -- (.07,.135);}}
]
    \foreach \x in {0,5.95,11.90}
        \node[block] at (\x,0) {$Q$};

    \foreach \y in {.85,.17,-.80}
        \draw[quantum] (-1.26,\y) -- (-.5,\y);
    \pic at (-.90,-.80) {bundle};

    \foreach \x in {0,5.95}{
        \begin{scope}[shift={(\x,0)}]
            \foreach \y in {.85,.17}{
                \draw[quantum] (.5,\y) -- (1.14,\y);
                \pic at (1.465,\y) {meter};
                \draw[classical] (1.79,\y) -- (2.55,\y);
            }
            \pic at (3.35,.51) {laptop};
            \draw[classical] (4.15,.51) -- (5.45,.51);
            \draw[quantum] (.5,-.80) -- (5.45,-.80);
            \pic at (.925,-.80) {bundle};
            \node[note,below] at (2.975,-.80) {unmeasured qubits};
        \end{scope}
    }

    \foreach \y in {.85,.17,-.80}
        \draw[quantum] (12.40,\y) -- (13.05,\y);
    \pic at (12.725,-.80) {bundle};
    \node[inner sep=0pt] at (13.48,0) {$\cdots$};
\end{tikzpicture}
\endgroup

%% file: parity-switch-network.tex
\begin{tikzpicture}[
    x=1.38cm,y=.70cm,
    rail/.style={draw=black!37,line width=.8pt},
    route/.style={draw=circuitblue,line width=1.4pt,
        preaction={draw=white,line width=3.5pt}},
    setting/.style={font=\small,inner sep=1pt}
]
    \foreach \x/\i/\bit/\from/\to in {
        0/1/1/0/1,1/2/0/1/1,2/3/1/1/0,3/4/1/0/1,
        5/4/1/1/0,6/3/1/0/1,7/2/0/1/1,8/1/1/1/0%
    }{
        \node[setting,above] at (\x+.5,.20) {$x_{\i}=\bit$};
        \draw[rail] (\x,\from-1) -- ++(.15,0) -- (\x+.85,\to-1) -- ++(.15,0);
        \draw[route] (\x,-\from) -- ++(.15,0) -- (\x+.85,-\to) -- ++(.15,0);
    }
    \draw[rail] (4,0) -- (5,0);
    \draw[route] (4,-1) -- (5,-1)
        node[midway,draw=black,fill=white,inner sep=2pt,font=\small] {$S^{-1}$};
    \foreach \r in {0,1}{
        \node[left,font=\small] at (0,-\r) {rail $\r$};
        \node[right,font=\small] at (9,-\r) {rail $\r$};
    }
\end{tikzpicture}

%% file: two-rail-correction.tex
\begin{minipage}{\linewidth}
\centering
\begin{tikzpicture}[
    qubit/.style={circle,fill=black,inner sep=1.7pt},
    pair/.style={line width=.85pt},
    measurement/.style={line width=1pt,dash pattern=on 0pt off 2.8pt,line cap=round},
    straight/.style={measurement,draw=circuitblue},
    crossed/.style={measurement,draw=circuitorange},
    bit label/.style={font=\small,inner sep=1pt}
]
    \foreach \leftx/\rightx/\bit in {0/1.65/a,2.70/4.35/b,6.25/7.90/b,8.95/10.60/a}{
        \draw[straight] (\leftx,0) -- (\rightx,0);
        \draw[straight] (\leftx,-1.2) -- (\rightx,-1.2);
        \draw[crossed] (\leftx,0) -- (\rightx,-1.2);
        \draw[crossed] (\leftx,-1.2) -- (\rightx,0);
        \node[bit label,above,text=circuitblue]
            at ({(\leftx+\rightx)/2},.10) {$\bit=0$};
        \node[bit label,anchor=west,text=circuitorange]
            at ({(\leftx+\rightx)/2+.23},-.60) {$\bit=1$};
    }

    \foreach \y in {0,-1.2}{
        \node[qubit] at (0,\y) {};
        \foreach \leftx/\rightx in {1.65/2.70,4.35/6.25,7.90/8.95,10.60/11.65}{
            \draw[pair] (\leftx,\y) -- (\rightx,\y);
            \node[qubit] at (\leftx,\y) {};
            \node[qubit] at (\rightx,\y) {};
        }
    }
    \path (4.35,-1.2) -- (6.25,-1.2)
        node[midway,draw,fill=white,inner sep=2pt] {$S^{-1}$};

    \node[anchor=east,align=right,font=\small] at (-.10,0)
        {rail 0\\[-1pt]$S^{a\oplus b}\lvert\psi\rangle$};
    \node[anchor=east,align=right,font=\small] at (-.10,-1.2)
        {rail 1\\[-1pt]$\lvert0\rangle$};
    \node[right,font=\small] at (11.65,0) {$P\lvert\psi\rangle$};
    \node[font=\small] at (2.175,.77) {Outward route};
    \node[font=\small] at (8.425,.77) {Return route};

    \draw[pair] (.45,-1.97) -- (1.10,-1.97);
    \node[qubit] at (.45,-1.97) {}; \node[qubit] at (1.10,-1.97) {};
    \node[right,font=\small] at (1.15,-1.97) {Bell pair};
    \draw[straight] (3.15,-1.97) -- (3.85,-1.97);
    \node[right,font=\small] at (3.90,-1.97) {straight pairing (bit 0)};
    \draw[crossed] (8.05,-1.97) -- (8.75,-1.97);
    \node[right,font=\small] at (8.80,-1.97) {crossed pairing (bit 1)};
\end{tikzpicture}

\end{minipage}

%% file: outward-rail-circuit.tex
\begin{minipage}{\linewidth}
\centering
\begin{quantikz}[
    row sep={0.5cm,between origins}, column sep=0.61cm,
    execute at end picture={
        \foreach \first/\last/\bit/\value/\pairing/\ink in {
            2/3/a/0/straight/{circuitblue},4/5/a/1/crossed/{circuitorange},
            6/7/b/0/straight/{circuitblue},8/9/b/1/crossed/{circuitorange}}{
            \draw[\ink,semithick] ([xshift=-2pt,yshift=3.5mm]\tikzcdmatrixname-1-\first.center)
                -- node[midway,above,align=center,font=\footnotesize,text=\ink]
                    {$\bit=\value$\\[-1pt]\pairing}
                ([xshift=2pt,yshift=3.5mm]\tikzcdmatrixname-1-\last.center);
        }
    }]
    \lstick{$\lvert a\rangle$} & \octrl{2} & \octrl{3} & \ctrl{2} & \ctrl{3} &           &           &          &          &          &          & \qw \\
    \lstick{$\lvert b\rangle$} &           &           &          &          & \octrl{4} & \octrl{6} & \ctrl{4} & \ctrl{6} &          &          & \qw \\
    \lstick{$S^{a\oplus b}\lvert\psi\rangle$}
                               & \ctrl{2}  &           & \ctrl{4} &          &           &           &          &          & \gate{H} & \meter{} & \setwiretype{c}\rstick{$z_{1,0}$} \\
    \lstick{$\lvert0\rangle$}  &           & \ctrl{3}  &          & \ctrl{1} &           &           &          &          & \gate{H} & \meter{} & \setwiretype{c}\rstick{$z_{1,1}$} \\
    \makeebit{$\lvert\Phi^+\rangle_{1,0}$}
                               & \targ{}   &           &          & \targ{}  &           &           &          &          &          & \meter{} & \setwiretype{c}\rstick{$x_{1,0}$} \\
    {}                         &           &           &          &          & \ctrl{3}  &           & \ctrl{5} &          & \gate{H} & \meter{} & \setwiretype{c}\rstick{$z_{2,0}$} \\
    \makeebit{$\lvert\Phi^+\rangle_{1,1}$}
                               &           & \targ{}   & \targ{}  &          &           &           &          &          &          & \meter{} & \setwiretype{c}\rstick{$x_{1,1}$} \\
    {}                         &           &           &          &          &           & \ctrl{3}  &          & \ctrl{1} & \gate{H} & \meter{} & \setwiretype{c}\rstick{$z_{2,1}$} \\
    \makeebit{$\lvert\Phi^+\rangle_{2,0}$}
                               &           &           &          &          & \targ{}   &           &          & \targ{}  &          & \meter{} & \setwiretype{c}\rstick{$x_{2,0}$} \\
    {}                         &           &           &          &          &           &           &          &          &          &          & \rstick{rail 0} \\
    \makeebit{$\lvert\Phi^+\rangle_{2,1}$}
                               &           &           &          &          &           & \targ{}   & \targ{}  &          &          & \meter{} & \setwiretype{c}\rstick{$x_{2,1}$} \\
    {}                         &           &           &          &          &           &           &          &          &          & \gate{S^{-1}} & \rstick{rail 1}
\end{quantikz}
\end{minipage}

%% file: two-rail-example.tex
\begin{minipage}{\linewidth}
\centering
\begin{tikzpicture}[
    dot/.style={circle,fill,inner sep=1.6pt},
    readout/.style={line width=1.3pt,dash pattern=on 0pt off 2.65pt,line cap=round},
    data pair/.style={black,line width=1.15pt},
    helper/.style={black!40},
    outcome/.style={font=\footnotesize,inner sep=1.5pt},
    selector label/.style={font=\small}
]
    \foreach \i/\leftx/\rightx/\endx/\src/\dst/\bit/\val/\ink in {
        1/0/1.65/2.70/0/0/a/0/circuitblue,
        2/2.70/4.35/6.25/0/1/b/1/circuitorange,
        3/6.25/7.90/8.95/1/0/b/1/circuitorange,
        4/8.95/10.60/11.65/0/0/a/0/circuitblue%
    }{
        \pgfmathtruncatemacro{\hsrc}{1-\src}
        \pgfmathtruncatemacro{\hdst}{1-\dst}
        \draw[readout,helper] (\leftx,{-1.2*\hsrc}) -- (\rightx,{-1.2*\hdst});
        \draw[helper,line width=.65pt] (\rightx,{-1.2*\hdst}) -- (\endx,{-1.2*\hdst});
        \draw[readout,draw=\ink] (\leftx,{-1.2*\src}) -- (\rightx,{-1.2*\dst});
        \draw[data pair] (\rightx,{-1.2*\dst}) -- (\endx,{-1.2*\dst});
        \foreach \x/\r/\key/\tone in {
            \leftx/\src/z/black,\rightx/\dst/x/black,
            \leftx/\hsrc/z/black!58,\rightx/\hdst/x/black!58%
        }{
            \ifnum\r=0 \def\side{above}\else\def\side{below}\fi
            \node[dot,color=\tone] at (\x,{-1.2*\r}) {};
            \node[outcome,\side,text=\tone] at (\x,{-1.2*\r}) {$\key_{\i,\r}$};
        }
        \node[selector label] at ({(\leftx+\rightx)/2},.77) {$\bit=\val$};
    }
    \node[dot] at (11.65,0) {};
    \node[dot,helper] at (11.65,-1.2) {};
    \node[draw,fill=white,inner sep=2pt] at (5.30,-1.2) {$S^{-1}$};
    \node[left,align=right,font=\small] at (-.45,0) {rail 0\\$S\lvert\psi\rangle$};
    \node[left,align=right,font=\small] at (-.45,-1.2) {rail 1\\$\lvert0\rangle$};
    \node[right,font=\small] at (11.65,0) {$P\lvert\psi\rangle$};
\end{tikzpicture}
\par\smallskip
\end{minipage}

%% file: teleportation-rounds.tex
\begingroup
\begin{tikzpicture}[
    x=1cm,y=.9cm,font=\small,
    wire/.style={line width=.55pt},
    gate/.style={draw,fill=white,minimum width=6.4mm,minimum height=6.2mm,
                 inner sep=1pt,font=\normalsize},
    adaptive/.style={rounded corners=1.5mm,draw=circuitorange!80,fill=circuitorange!9,
                     minimum width=29mm,minimum height=16mm,inner sep=0pt,align=center},
    feed/.style={feedback wire,-{Latex[length=2mm,width=2mm]}},
    bit/.style={above,inner sep=2pt},
    heading/.style={font=\small\bfseries,inner sep=0pt},
    note/.style={font=\footnotesize,inner sep=1pt}
]
    \node[heading] at (1.79,.76) {Preparation};
    \node[heading,text=circuitblue!80!black] at (4.48,.76) {Round 1};
    \node[heading,text=circuitorange!75!black] at (7.85,.76) {Round 2};
    \node[heading,text=circuitorange!75!black] at (11.90,.76) {Round 3};

    \draw[wire] (.42,0) node[left] {$\ket{\psi}$} -- (4.22,0);
    \foreach \k/\y/\endx in {1/-.95/4.22,2/-2.85/6.40,3/-4.75/10.45}{
        \draw[wire] (\endx,\y) -- (.96,\y)
            .. controls (.26,\y) and (.26,\y-.95) .. (.96,\y-.95);
    }
    \draw[wire] (.96,-1.90) -- (6.40,-1.90);
    \draw[wire] (.96,-3.80) -- (10.45,-3.80);
    \draw[wire] (.96,-5.70) -- (13.35,-5.70) node[right] {output};
    \foreach \k/\y in {1/0,2/-1.90,3/-3.80}{
        \node[gate] at (1.30,\y) {$C_{\k}$};
        \node[gate] at (2.35,\y) {$T$};
    }
    \node[note] at (4.35,-3.325) {last pair of gadget 2};
    \node[note] at (4.35,-5.225) {last pair of gadget 3};

    \path[rounded corners=1.5mm,draw=circuitblue!70,fill=circuitblue!8]
        (3.94,.19) rectangle (5.02,-1.14);
    \draw[wire] (3.94,0) -- (4.22,0) (3.94,-.95) -- (4.22,-.95);
    \draw[circuitblue!85!black,line width=.85pt] (4.22,0)
        .. controls (4.86,0) and (4.86,-.95) .. (4.22,-.95);
    \coordinate (cap) at (4.70,-.475);
    \foreach \k/\x/\y in {2/7.85/-2.375,3/11.90/-4.275}{
        \node[adaptive] (g\k) at (\x,\y) {Gadget $\k$\\[-1pt]Bell measurements};
        \node[inner sep=0pt] at (\x-1.80,\y+.08) {$\vdots$};
    }

    \draw[feed] (cap) -- node[bit,pos=.20] {$m_1$} (12.55,-.475)
        -- (12.55,-3.475);
    \fill[circuitblue!85!black] (cap) circle (1.9pt);
    \draw[feed] (7.85,-.475) -- (g2.north);
    \fill (7.85,-.475) circle (1.7pt);
    \draw[feed] (g2.east) -- node[bit,midway] {$m_2$} (11.25,-2.375)
        -- (11.25,-3.475);
    \draw[feedback wire] (g3.east) -- (14.18,-4.275) node[right] {$m_3$};
\end{tikzpicture}
\endgroup

%% file: bell-switch-hadamard.tex
\begin{quantikz}[row sep={0.63cm,between origins}, column sep=0.29cm, align equals at=3]
    \lstick{$s$}   & \gate[style={fill=circuitblue!12,draw=circuitblue}]{H}
                              &            &            & \ctrl{1}   & \ctrl{1}   & \ctrl{2}   & \ctrl{2}   &          & \qw \\
    \lstick{$u_0$} &          & \ctrl{2}   &            & \ctrl{2}   & \ctrl{3}   &            &            & \gate{H} & \qw \\
    \lstick{$u_1$} &          &            & \ctrl{2}   &            &            & \ctrl{1}   & \ctrl{2}   & \gate{H} & \qw \\
    \lstick{$v_0$} & \gate{H} & \control{} &            & \control{} &            & \control{} &            & \gate{H} & \qw \\
    \lstick{$v_1$} & \gate{H} &            & \control{} &            & \control{} &            & \control{} & \gate{H} & \qw
\end{quantikz}
\quad$=$\quad
\begin{quantikz}[row sep={0.63cm,between origins}, column sep=0.29cm, align equals at=3]
    \lstick{$s$}   &          &            &            & \targ{}   & \targ{}   & \targ{}   & \targ{}   & \gate[style={fill=circuitblue!12,draw=circuitblue}]{H} & \qw \\
    \lstick{$u_0$} &          & \ctrl{2}   &            & \ctrl{-1} & \ctrl{-1} &           &           & \gate{H} & \qw \\
    \lstick{$u_1$} &          &            & \ctrl{2}   &           &           & \ctrl{-2} & \ctrl{-2} & \gate{H} & \qw \\
    \lstick{$v_0$} & \gate{H} & \control{} &            & \ctrl{-2} &           & \ctrl{-1} &           & \gate{H} & \qw \\
    \lstick{$v_1$} & \gate{H} &            & \control{} &           & \ctrl{-3} &           & \ctrl{-2} & \gate{H} & \qw
\end{quantikz}

%% file: grid-ccx.tex
\begingroup
\colorlet{pairOne}{circuitblue}
\colorlet{pairTwo}{circuitorange}
\definecolor{pairThree}{HTML}{298566}
\definecolor{pairFour}{HTML}{94568E}
\newcommand{\gridbit}[2]{%
    \tikz[baseline=(entry.base)]{
        \node[circle,minimum size=6.4mm,inner sep=0pt,outer sep=0pt,
              draw=#1!80,line width=0.55pt,fill=#1!20] (entry) {$#2$};
    }%
}
\setlength{\arraycolsep}{3pt}
\(
    \left(\,\begin{matrix}
        \gridbit{pairOne}{a_1}   & \gridbit{pairTwo}{a_1} \\[6pt]
        \gridbit{pairThree}{a_2} & \gridbit{pairFour}{a_2}
    \end{matrix}\,\right)
    \qquad
    \left(\,\begin{matrix}
        \gridbit{pairOne}{b_1} & \gridbit{pairThree}{b_1} \\[6pt]
        \gridbit{pairTwo}{b_2} & \gridbit{pairFour}{b_2}
    \end{matrix}\,\right)
    \qquad\qquad
    \begin{aligned}
        \gridbit{pairOne}{t_1}   &\gets t_1 \oplus a_1 b_1 \\
        \gridbit{pairTwo}{t_2}   &\gets t_2 \oplus a_1 b_2 \\
        \gridbit{pairThree}{t_3} &\gets t_3 \oplus a_2 b_1 \\
        \gridbit{pairFour}{t_4}  &\gets t_4 \oplus a_2 b_2
    \end{aligned}
\)
\endgroup

%% file: bell-switch-t.tex
\begingroup
\tikzset{
    switch block/.style={rounded corners=1.4mm,draw=#1!55,fill=#1!9,
                         line width=.5pt,inner xsep=.5pt,inner ysep=2.5pt},
    switch caption/.style={label position=below,anchor=north,yshift=-3mm,
                           inner sep=1pt,font=\footnotesize,text=#1!78!black},
    switch T/.style={draw=circuitorange!85!black,fill=circuitorange!18,
                     text=circuitorange!75!black,line width=.85pt}
}
\newcommand{\fixedSwitchBlock}{%
    \gategroup[wires=5,steps=3,background,style={switch block=circuitblue},
               label style={switch caption=circuitblue}]{Fixed Clifford}}
\newcommand{\switchGateBlock}[2]{%
    \gategroup[wires=5,steps=#1,background,style={switch block=circuitorange},
               label style={switch caption=circuitorange}]{#2}}
\begin{quantikz}[row sep={0.63cm,between origins},column sep=0.33cm,align equals at=3]
    \lstick{$s$}   & & \fixedSwitchBlock & & &
        \targ{}\switchGateBlock{4}{Toffolis} & \targ{} & \targ{} & \targ{} & \gate{H} & \qw \\
    \lstick{$u_0$} & \gate[style={switch T}]{T} & & \ctrl{2} & &
        \ctrl{-1} & \ctrl{-1} & & & \gate{H} & \qw \\
    \lstick{$u_1$} & & & & \ctrl{2} &
        & & \ctrl{-2} & \ctrl{-2} & \gate{H} & \qw \\
    \lstick{$v_0$} & & \gate{H} & \control{} & &
        \ctrl{-2} & & \ctrl{-1} & & \gate{H} & \qw \\
    \lstick{$v_1$} & & \gate{H} & & \control{} &
        & \ctrl{-3} & & \ctrl{-2} & \gate{H} & \qw
\end{quantikz}%
\quad$=$\quad%
\begin{quantikz}[row sep={0.63cm,between origins},column sep=0.33cm,align equals at=3]
    \lstick{$s$}   & \fixedSwitchBlock & & & \switchGateBlock{5}{$T$ and Toffolis} &
        \targ{} & \targ{} & \targ{} & \targ{} & \gate{H} & \qw \\
    \lstick{$u_0$} & & \ctrl{2} & & \gate[style={switch T}]{T} &
        \ctrl{-1} & \ctrl{-1} & & & \gate{H} & \qw \\
    \lstick{$u_1$} & & & \ctrl{2} & &
        & & \ctrl{-2} & \ctrl{-2} & \gate{H} & \qw \\
    \lstick{$v_0$} & \gate{H} & \control{} & & &
        \ctrl{-2} & & \ctrl{-1} & & \gate{H} & \qw \\
    \lstick{$v_1$} & \gate{H} & & \control{} & &
        & \ctrl{-3} & & \ctrl{-2} & \gate{H} & \qw
\end{quantikz}
\endgroup